\documentclass[aps,prb,reprint,superscriptaddress,longbibliography,floatfix]{revtex4-2}
\usepackage{amsmath,amssymb,graphics,epsfig,epstopdf,color,verbatim,ulem,braket,tabularx}
\usepackage{multirow}
\usepackage[colorlinks,linkcolor=blue,citecolor=blue,urlcolor=blue,bookmarks=false]{hyperref}

\usepackage{listings}
\usepackage{cancel}
\usepackage{mathrsfs}
\usepackage{soul}
\usepackage{color}
\usepackage{url}
\usepackage{siunitx}
\usepackage{booktabs}

\hypersetup{
    colorlinks=true,
    linkcolor=blue,
    urlcolor=blue
}

\begin{document}

\title{Correlated electronic structure of K$_2$Cr$_3$As$_3$}

\author{Changming Yue}
\email{yuecm@sustech.edu.cn}
\affiliation{State Key Laboratory of Quantum Functional Materials, Department of Physics, Southern University of Science and Technology, Shenzhen 518055, China}
\affiliation{Quantum Science Center of Guangdong-Hong Kong-Macao Greater Bay Area, Shenzhen 518045, China}

\author{Francesco Petocchi}
\email{francesco.petocchi@unifr.ch}
\affiliation{Department of Physics, University of Fribourg, 1700 Fribourg, Switzerland}
\affiliation{Institute of Theoretical and Computational Physics, Graz University of Technology, 8010 Graz, Austria}

\author{Shintaro Takayoshi}
\affiliation{Department of Physics, Konan University, 658-8501 Kobe, Japan}

\author{Thierry Giamarchi}
\affiliation{Department of Quantum Matter Physics, University of Geneva, 1211 Geneva, Switzerland}

\author{Philipp Werner}
\email{philipp.werner@unifr.ch}
\affiliation{Department of Physics, University of Fribourg, 1700 Fribourg, Switzerland}

\begin{abstract}
K$_2$Cr$_3$As$_3$ is a quasi-one-dimensional spin-triplet superconductor that has recently attracted renewed attention following phase-sensitive experiments and photoemission studies. Standard approaches based on density functional theory and the random phase approximation fail to account for the electronic structure revealed by photoemission spectroscopy. Here, we combine an {\it ab initio} analysis of a five-orbital extended Hubbard model with a minimal two-orbital chain model to elucidate key features of the Fermi surface and the power-law suppression of low-energy spectral weight. By comparing dynamical mean-field theory (DMFT) and extended dynamical mean-field theory (EDMFT), we demonstrate that only EDMFT, which incorporates nonlocal Coulomb interactions, correctly reproduces the observed Fermi-surface sheets. The two-orbital model derived from the EDMFT results provides an approximate realization of an SU(4) Hubbard chain and is investigated using density-matrix renormalization group (DMRG) calculations and analytical methods. While the model with {\it ab initio} inspired local interactions yields nearly gapless Tomonaga-Luttinger-liquid behavior, it fails to reproduce the experimentally observed linear suppression of the density of states near the Fermi energy. Both the (E)DMFT and DMRG results point to a crucial role of nonlocal interactions between Cr $d$ electrons in extended molecular orbitals.
\end{abstract}

\maketitle

\section{Introduction}
The quasi–one‐dimensional superconductor K$_2$Cr$_3$As$_3$ crystallizes in the hexagonal P$\bar{6}$m2 structure with one-dimensional double‐walled [(Cr$_3$As$_3$)$^{2-}$]$_\infty$ nanotubes separated by columns of K$^+$ ions, and exhibits bulk superconductivity below $T_c=6.1\,$K with strong electron correlations \cite{Bao2015}. 
It has been identified as a spin-triplet superconductor with a
$c$-axis-oriented vector order parameter and point nodes \cite{Yang2021,Zheng2022}.
Phase‐sensitive SQUID experiments on exfoliated K$_2$Cr$_3$As$_3$ demonstrated a pronounced second‐harmonic component and a 0–$\pi$ phase crossover in the current–phase relation, providing direct evidence for the $p$‐wave pairing symmetry \cite{Zhang2024}.
Spin‐triplet pairing was further supported by penetration‐depth measurements \cite{PenetrationDepth2015}, 
which show a linear temperature dependence at low $T$. 
Very recently, $^{75}$As NMR measurements revealed three distinct superconducting phases in K$_2$Cr$_3$As$_3$, as well as field- and temperature-driven rotations of the $d({\bf k})$-vector and changes of the nodal structure, establishing this compound as a tunable platform for spin-triplet topological superconductivity \cite{Ogawa2026}.

Angle‐resolved photoemission spectroscopy (ARPES) measurements have mapped two linearly dispersing quasi‐1D bands and revealed deviations from density‐functional theory (DFT) predictions, indicating that conventional band theory cannot capture the correct Fermi‐surface topology in K$_2$Cr$_3$As$_3$ \cite{Watson2017}.  They also revealed a power‐law suppression of spectral weight near the Fermi level, which was interpreted as a signature of Tomonaga–Luttinger‐liquid behavior  \cite{Watson2017}.   

Early theoretical models—ranging from minimal three‐band random phase approximation (RPA) analyses to five‐orbital tight‐binding Hamiltonians—suggest spin‐triplet $p_z$ pairing mediated by ferromagnetic fluctuations \cite{Wu2015PRB,Xu2020npj,Zhang2022H}, but none have provided a quantitatively accurate description of the correlated electronic structure consistent with ARPES.  In particular, DFT and RPA treatments 
miss subtle correlation effects originating from the interplay of local and nonlocal Coulomb interactions with energy level splittings,
leading to discrepancies in the quasiparticle renormalizations and Fermi‐surface sheets.  Indeed, complementary theoretical frameworks based on density‐functional and beyond–mean‐field methods emphasized the role of Coulomb screening and intersite correlations in stabilizing unconventional superconductivity in K$_2$Cr$_3$As$_3$ and its analogues \cite{Zhou2017}. 

In this work, we first employ dynamical mean‐field theory (DMFT) \cite{Georges1996,Kotliar2006} and 
extended DMFT (EDMFT) \cite{sun2002} to solve a realistic five‐orbital Hamiltonian derived from maximally localized Wannier functions.  By incorporating both local and nonlocal Coulomb interactions and treating the latter beyond the static mean field level, our EDMFT calculations reproduce the band dispersions and Fermi‐surface topology observed in ARPES. 
To understand the spectral weight suppression near the Fermi level, we then derive a minimal two-orbital chain model from the EDMFT solution, which turns out to be an approximate realization of a 1D SU(4) symmetric Hubbard model. The solution of this model using the density matrix renormalization group (DMRG) and time-evolving block decimation (TEBD)~\cite{White1992,Schollwock2011,Vidal2004}, as well as analytical approaches, confirms the critical role of nonlocal interactions and quasi-one-dimensionality in shaping the low-energy electronic structure of K$_2$Cr$_3$As$_3$. 

The paper is organized as follows. In Sec.~\ref{sec_model} we derive the {\it ab initio} model for K$_2$Cr$_3$As$_3$ and briefly describe the DMFT, EDMFT and DMRG methods. In Sec.~\ref{sec_results} we present the results for the correlated electronic bands and Fermi surface, as well as the analysis of the effective two-orbital model. 
Section~\ref{sec_conclusions} contains a summary of the results.

\section{Model and Method}
\label{sec_model}

\subsection{{\it Ab initio} multi-orbital Hubbard model} 
\begin{figure*}[htp!]
\includegraphics[clip,width=0.8\paperwidth,angle=0]{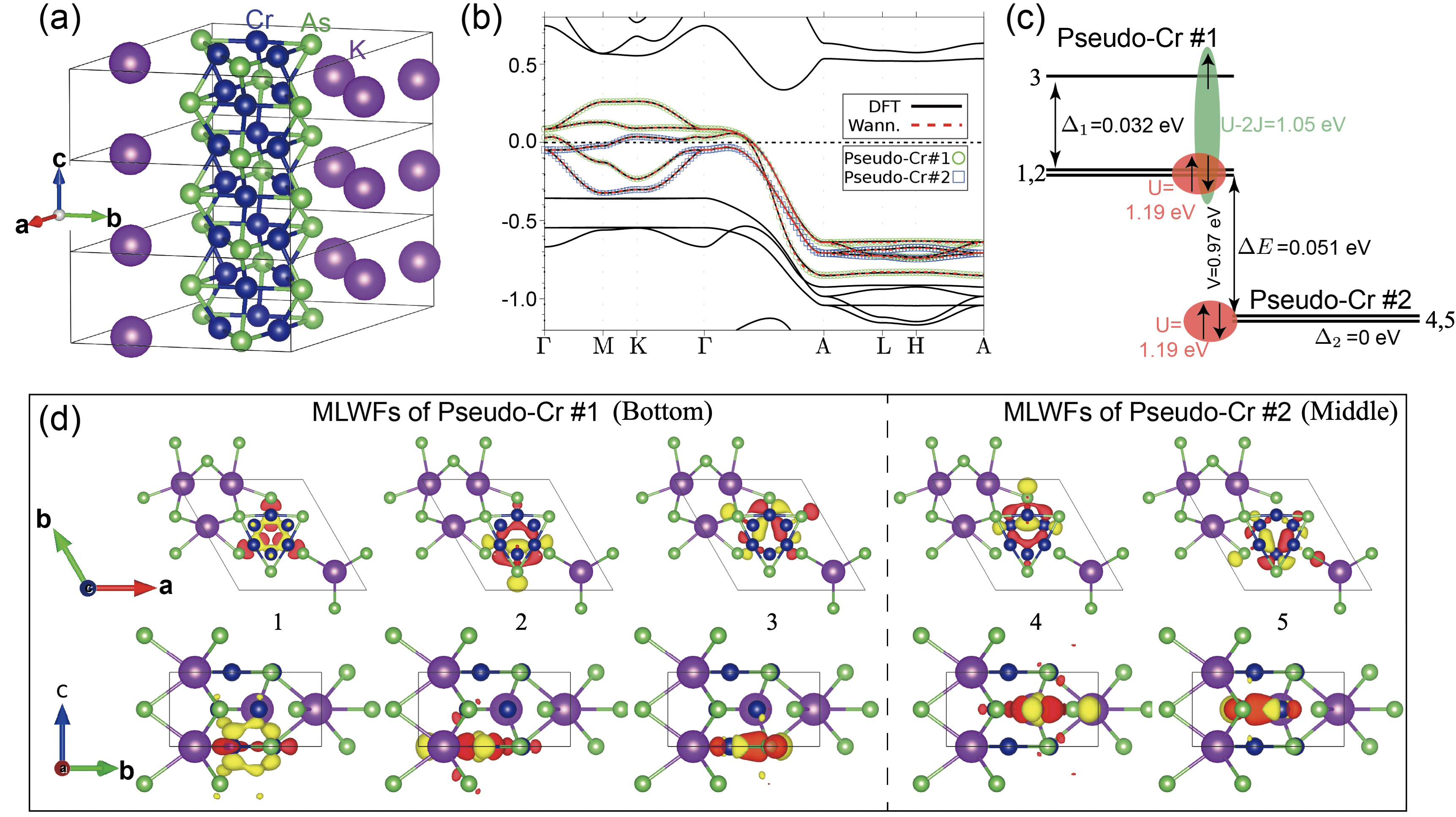}
\caption{Crystal structure and electronic structure of K$_2$Cr$_3$As$_3$. (a) The unit cell of bulk K$_2$Cr$_3$As$_3$. Three repeated unit cells are shown for a better illustration of the tube-like structure of Cr$_3$As$_3$. (b) The DFT bands (black solid lines) and their Wannier interpolations (red dashed lines). The $y$-axis is in units of eV. The projected spectral weights for the MLWFs at pseudo-Cr atom $\#1$ ($\#2$) are shown by the size of the empty green circles (blue squares). (c) The bare energy levels of the MLWFs and their splitting. The energy difference between the two pseudo-Cr atoms is $\Delta E$=0.051 eV. Two electrons sitting on each MLWF feel an average local Coulomb repulsion $U=1.19$ eV. Two electrons sitting on MLWFs on different pseudo Cr atoms feel an average non-local Coulomb repulsion $V$=0.97 eV. There is also a Hund coupling $J=(1.19-1.05)/2\approx$ 0.07 eV acting on the MLWFs at each site. (The $U-3J$ term, spin-flip term, and pair-hopping are not schematically illustrated in panel (c).) (d) The left (right) subpanel shows the MLWFs 1-3 (4-5) of pseudo-Cr $\#1$ ($\#2$) localized at the center of the bottom (middle) Cr-trimer in the unit cell. The isosurfaces of the MLWFs are set to $+1.5$ with yellow color and $-1.5$ with red color. Both panels (a) and (d) are plotted using VESTA \cite{VESTA}. 
}
\label{fig:dft}
\end{figure*}

As shown in Fig.~\ref{fig:dft}(a), within each crystallographic unit cell, the Cr atoms form two parallel planes normal to $\mathbf{c}$, separated by $|\mathbf{c}|/2$. Each plane contains three Cr atoms arranged as an equilateral triangle, and the Cr$_3$ triangles at $z=0$ and $z=\tfrac{1}{2}\mathbf{c}$ are related by a $180^\circ$ rotation about the $c$ axis.  We performed DFT calculations using the projector augmented-wave (PAW) \cite{blochl1994projector} method implemented in the Vienna Ab initio Simulation Package (VASP) \cite{kresse1996efficient}. The exchange-correlation interaction was treated within the generalized gradient approximation (GGA) using the Perdew-Burke-Ernzerhof (PBE) functional \cite{perdew1996generalized}. The band structure is shown by the black solid lines in Fig.~\ref{fig:dft}(b).  We  construct a minimal five-band Hubbard model $H=H_{\mathrm{TB}}+H_{\mathrm{int}}$ consisting of a realistic tight-binding (TB) term $H_\mathrm{TB}$ and a multi-orbital interaction term $H_{\mathrm{int}}$. The TB Hamiltonian for the five low-energy bands (Fig.~\ref{fig:dft}(b)) of K$_2$Cr$_3$As$_3$ was obtained using the maximally-localized Wannier functions (MLWFs) procedure implemented in  Wannier90 \cite{wannier90,Pizzi_2020}.
Following Ref.~\cite{Cuono2019},   
we define one pseudo-Cr atom (termed pseudo-Cr \#1) with three localized trial functions located at the center of the bottom Cr-trimer and another pseudo-Cr atom (termed pseudo-Cr \#2) with two localized trial functions at the center of the middle Cr-trimer. The TB bands (red dashed lines) fit well with the DFT ones (see Fig.~\ref{fig:dft}(b)). The spectral weights of pseudo-Cr \#1 are marked with green circles and those of pseudo-Cr \#2 are marked with blue squares. The MLWFs are molecular-orbital-like, spanning over Cr-trimers inside a given layer, as shown in Fig.~\ref{fig:dft}(d). As a consequence, they have relatively large spreads $\Omega=$ 13.5, 10.2, 10.2, 10.7, 10.7 $\mathrm{\AA^2}$ (from left to right), as listed in Tab.~\ref{tab:U_combined}. (Note that the typical spreads for $d$-like orbitals are O(1) $\mathrm{\AA^2}$.) 
The bare energy levels (in units of eV) from DFT are 
\begin{equation}
\label{eq:E_bare}
\varepsilon^{\text{DFT}}_i=\{-0.222,-0.255,-0.255,-0.305,-0.305\},
\end{equation}
where the first 3 (last 2) entries are for pseudo-Cr \#1 (2). The corresponding bare crystal field  splittings are $\Delta_1=\varepsilon_{3}-\varepsilon_{1,2}=0.032$ eV and $\Delta_2=\varepsilon_{5}-\varepsilon_{4}$= 0 eV. Furthermore, there is a bare energy level difference between these two subspaces: $\varepsilon_{1,2}-\varepsilon_{4,5}=0.051$ eV. 

The material is strongly anisotropic. The hopping along the ${\bf c}$-direction is much larger than that along the ${\bf a}$ or ${\bf b}$ direction. For example, $t^{(0,0,\pm1)}_{ii}=\{+0.272,0.168,0.168,0.157,0.157\}$~eV, while $t^{(1,0,0)}_{ii}=\{-0.015,-0.010,0.028,-0.011,0.021\}$~eV. Other hopping amplitudes are listed in Appendix \ref{sec:App-A}. 
As a result of this anisotropy, the bandwidth $W$ of each orbital is mainly coming from the hopping along the ${\bf c}$ direction, $W_i \approx 4 |t^{(0,0,\pm1)}|\approx\{1.09,0.67,0.67,0.63,0.63 \}$ eV. The bandwidth of orbital 1 is $\sim$1.6 times larger than that of the other orbitals.

\begin{table}
  \centering
  \caption{(a) Orbital spreads and (b,c) effective Coulomb interactions $U_{\mathrm{ijkl}}$ between MLWFs . The first 3 (last 2) orbitals belong to the pseudo-Cr \# 1 (pseudo-Cr \#2) atom. 
  }
  \label{tab:U_combined}
  \small
  \begin{tabular}{ >{\bfseries}m{1.0cm}m{0.7cm}m{0.7cm}m{0.7cm}m{0.7cm}m{0.7cm}}
    \toprule
    \multicolumn{6}{c}{\textbf{(a) Spreads } (Å$^2$)} \\
    \hline
    Orbital & 1      & 2      & 3      & 4      & 5      \\
    \hline
    & 13.51 & 10.17 & 10.17 & 10.74 & 10.74 \\
    \midrule

    \multicolumn{6}{c}{\textbf{(b) $U_{iijj}$} (eV)} \\
    \midrule
    Orbital & 1      & 2      & 3      & 4      & 5      \\
    \hline
    1       & 1.0832 & 0.9968 & 0.9968 & 0.9652 & 0.9652 \\
     \hline
    2       & 0.9968 & 1.2147 & 1.0681 & 0.9657 & 0.9758 \\
     \hline
    3       & 0.9968 & 1.0681 & 1.2147 & 0.9758 & 0.9657 \\
     \hline
    4       & 0.9652 & 0.9657 & 0.9758 & 1.2182 & 1.0670 \\
     \hline
    5       & 0.9652 & 0.9758 & 0.9657 & 1.0670 & 1.2182 \\
     \midrule
    \multicolumn{6}{c}{\textbf{(c) $U_{ijji}=U_{ijij}$} (eV) } \\
     \hline
    Orbital & 1      & 2      & 3      & 4      & 5      \\
    \hline
    1       & 1.0832 & 0.0705 & 0.0705 & 0.0256 & 0.0256 \\
     \hline
    2       & 0.0705 & 1.2147 & 0.0733 & 0.0118 & 0.0184 \\
     \hline
    3       & 0.0705 & 0.0733 & 1.2147 & 0.0184 & 0.0118 \\
     \hline
    4       & 0.0256 & 0.0118 & 0.0184 & 1.2182 & 0.0756 \\
     \hline
    5       & 0.0256 & 0.0184 & 0.0118 & 0.0756 & 1.2182 \\
    \bottomrule
  \end{tabular}
\end{table}

The second term of the multi-orbital Hubbard model describes the effective Coulomb interactions $H_{\mathrm{int}}=\sum_{ijkl}U_{ijkl}c^\dagger_ic_j^\dagger c_l c_k$, where the indices $i,j,k,l$ 
are composite indices for sites, orbitals and spin. 
Either all four site indices refer to the same pseudo-Cr atom (local interaction terms), or two refer to one pseudo-Cr atom and the other two to a nearest neighbor (NN non-local interactions). 
We calculated the realistic interaction parameters  
$U_{ijkl}$ (see Tab.~\ref{tab:U_combined}) using the constrained random phase approximation (cRPA) \cite{cRPA2004} procedure implemented in VASP.  
The intra-orbital Coulomb repulsions can be read off from $U_{iiii}$, and exhibit a slight difference between orbital 1 ($U_{1111}$=1.083 eV) and the rest ($U_{iiii,i>1}\approx 1.22$ eV), which is a consequence of the larger spread of orbital 1.  
As shown in Sec.~\ref{sec_results}, 
including the effect of local charge fluctuations in the effective EDMFT interaction further enhances this orbital differentiation.
The orbital-dependent bandwidth $W_i$ also plays a role in the orbital differentiation, resulting in interaction over bandwidth ratios of $U_{iiii}/W_i=\{0.99,1.81,1.81,1.93,1.93\}$. Hence, the middle Cr layer (orbitals 4 and 5) has effectively stronger on-site repulsions than the bottom Cr layer (orbitals 1-3). Also, orbitals 2 and 3 are more strongly correlated than orbital 1.

As for the inter-orbital terms, we note that the two pseudo-Cr atoms are separated by $\frac{1}{2}{\boldsymbol{c}}$, so the $U_{iijj}^{i\le3;j\ge4}$ are essentially non-local Coulomb repulsions between adjacent Cr-trimers with average magnitude $V\approx \frac{1}{6}\sum_{i\le3,j\ge4} U_{iijj} \approx 0.97$ eV comparable to the local ones. Based on this observation we expect that in K$_2$Cr$_3$As$_3$ the long-ranged nature of the electron-electron interaction is relevant and requires a treatment which goes beyond the static mean-field approximation. 
As the distance between the Cr$_3$As$_3$ tubes is nearly 10 \AA  \, ($|{\bf a}|=|{\bf b}|=9.98$ \AA), while the distances between adjacent Cr-trimers are only 0.5$|{\bf c}|\approx2.12$ \AA, we neglect the non-local interactions in the ${\bf a}$, ${\bf b}$ plane. 
\\[4mm]

\subsection{DFT+DMFT formalism}

In the DMFT analysis, we will present two different treatments of the Coulomb interactions, with the original (non-averaged) $U_{ijkl}$ and with the interactions averaged over all orbitals. 
Specifically, in the symmetrized case, we assume a rotationally invariant Kanamori interaction \cite{Kanamori_1963} for each pseudo-Cr atom. The intra-orbital interaction is $U=\frac{1}{5}\sum_{i=1}^5U_{iiii}\approx 1.19 $ eV and  Hund's coupling $J\approx (J_1+J_2)/2 \approx 0.073 $ eV. Here, $J_1=0.0705$ and $J_2=0.0756$ are the Hund couplings of the two sites, which are almost the same.   
The symmetrized interaction term reads 
\begin{widetext}
\begin{align}
H_{\mathrm{int}} =& \sum_i \sum_{k=1,2}
\Bigg[
  \;U \sum_{\alpha_k} n_{i\alpha_k\uparrow}\,n_{i\alpha_k\downarrow}\nonumber
  + (U-2J)\sum_{\alpha_k<\beta_k}\sum_\sigma n_{i\alpha_k\sigma}\,n_{i\beta_k\bar\sigma}\nonumber
+ (U-3J)\sum_{\alpha_k<\beta_k}\sum_\sigma n_{i\alpha_k\sigma}\,n_{i\beta_k\sigma}\nonumber\\
  & -\,J\sum_{\alpha_k\neq\beta_k}
     \Bigl(
       c^{\dagger}_{i\alpha_k\uparrow}c^{\dagger}_{i\alpha_k\downarrow}
       c_{i\beta_k\uparrow}c_{i\beta_k\downarrow}
       + 
       c^{\dagger}_{i\alpha_k\uparrow}c_{i\alpha_k\downarrow}
       c^{\dagger}_{i\beta_k\downarrow}c_{i\beta_k\uparrow}
     \Bigr)
\Bigg] 
+V\sum_{i}n_{1,i}\,(n_{2,i}+n_{2,i-1})\,.
\label{eq:Hint_symm}
\end{align}
\end{widetext}
Here, $i$ runs over the unit cells, $k\in\{1,2\}$ is an index for the pseudo-Cr atoms, and $\bar\sigma$ denotes the spin opposite to $\sigma$. When $k=1$ ($k=2$), $\alpha_k$ and $\beta_k$ run over the MLWFs $\{1,2,3\}$ ($\{4,5\}$). 

In the DMFT treatment, we keep only the intra-unit cell $V$ term but neglect the inter-unit cell one. This allows us to map the lattice problem onto the solution of an effective five-orbital Hubbard model with ``local" interactions parametrized by $U$, $J$ and $V$. In particular, the non-local interactions inside of each unit-cell are treated 
as inter-orbital density-density terms. 
Since all five orbitals are contained in the impurity model,
no double-counting term is needed. 

We solve the impurity model using continuous-time quantum Monte Carlo simulations based on the hybridization expansion (CT-HYB) \cite{Werner2006,Gull2011}, as implemented in iQist \cite{HUANG2015140,iqist}.

\subsection{DFT+EDMFT formalism}

A better description of the effect of the non-local interaction $V$ between the pseudo-Cr atoms can be obtained by solving the five-band model using EDMFT. 
In this approach, long-range interactions are encoded in the dynamical structure of an effective local interaction $\mathcal{U}_{ijkl}\left(i\Omega_n\right)$, which is updated in a self-consistent manner by extending the standard DMFT equations to bosonic fields ($\Omega_n$ denotes a bosonic Matsubara frequency). Within this framework, the local impurity polarization $\Pi^{\text{imp}}\left(i\Omega_{n}\right)$ is used to screen a ${\bf k}$-dependent bare interaction $U_{ijkl}\left({\bf k}\right)$. The latter is constructed from the real-space couplings reported in Tab.~\ref{tab:U_combined}, following a procedure analogous to that used for computing $H_{\text{TB}}({\bf k})$ from the real-space hopping terms. Specifically, the local component $U_{ijkl}^{(0,0,0)}$ corresponds to the full interaction,   
while nearest-neighbor couplings in the chain direction $U_{iijj}^{(0,0,\pm1)}$ and $U_{ijji}^{(0,0,\pm1)} = U_{ijij}^{(0,0,\pm1)}$ are blocks where the off-diagonal indices label different pseudo-Cr orbitals: $i \in \lbrace1,2,3\rbrace$ (pseudo-Cr\#1) and $j \in \lbrace4,5\rbrace$ (pseudo-Cr\#2). The Dyson equation for the lattice bosonic propagator $W_{ijkl}\left({\bf k},i\Omega_n\right)$ then reads
\begin{equation}
\begin{aligned}
\label{eq:Wlat}
W\left({\bf k},i\Omega_{n}\right)=\frac{U\left({\bf k}\right)}{1 - U\left({\bf k}\right)\Pi^{\text{imp}}\left(i\Omega_{n}\right)},
\end{aligned}
\end{equation}
where we have omitted tensor indices for compactness. 
Finally, the local effective interaction is obtained by un-screening the local projection of the bosonic propagator $W\left(i\Omega_{n}\right)=1/N_{\mathbf{k}}\sum_{\mathbf{k}}W\left({\bf k},i\Omega_{n}\right)$ using the impurity polarization, yielding the effective interaction of the impurity problem
\begin{equation}
\begin{aligned}
\label{eq:curlyU}
\mathcal{U}\left(i\Omega_{n}\right) = \frac{W\left(i\Omega_{n}\right)}{1 + \Pi^{\text{imp}}\left(i\Omega_{n}\right)W\left(i\Omega_{n}\right)}.
\end{aligned}
\end{equation}
All bosonic fields are expressed in a product basis, resulting in an $N^2_{\text{orb}} \times N^2_{\text{orb}}$ matrix representation which is used to solve Eqs.~\eqref{eq:Wlat} and ~\eqref{eq:curlyU}. In the construction of the two-particle quantities we retain all elements derived from Tab.~\ref{tab:U_combined} without averaging different components as we did in the DMFT case.

In the solution of the EDMFT equations, we again consider a five-orbital impurity problem containing both pseudo-Cr atoms, which allows an explicit treatment of the non-local interactions within the unit cell. 
Longer-range interactions, encoded in the ${\bf k}$-dependence of the bare interaction $U({\bf k})$, influence the impurity problem through the dynamical structure of the local effective interaction $\mathcal{U}\left(i\Omega_{n}\right)$ \cite{Werner2016}. The solution of the impurity problem, obtained using a continuous-time quantum Monte Carlo solver in the segment picture (CT-SEG) \cite{Werner2006} capable of treating retarded density-density interactions \cite{Werner2007,Werner2010}, yields the density-density components $\Pi^{\text{imp}}_{iijj}\left(i\Omega_{n}\right)$ of the polarization tensor used in Eqs.~\eqref{eq:Wlat} and \eqref{eq:curlyU}, as well as the diagonal self-energy matrix employed to compute the lattice Green's function. 
As a result, only the corresponding density-density components from Tab.~\ref{tab:U_combined} are effectively screened, as can be seen in Tab.~\ref{tab:curlyU_combined} where we report the converged values of the effective local interaction  $\mathcal{U}_{iijj}\left(i\Omega_{n}=0\right)$. 
Our solver treats the density-density components of the orbital-dependent Kanamori interaction, which includes some Hund coupling effects, but the spin-flip ($J_s$) and pair hopping ($J_p$) terms are not included in the impurity problem. This is a reasonable approximation, since within DMFT, the effects of the $J_{s,p}$ terms on the electronic structure near the Fermi surface are found to be negligible. Double-counting corrections are not needed, since all five orbitals are treated within the impurity model, and relative energy shifts between the orbital manifolds are taken into account by the self-energies.

\begin{table}[htb]
  \centering
  \caption{Screened value of the effective density-density interaction in the self-consistent solution. Note that the components most affected by charge fluctuations are those related to pseudo-Cr \#2.}
  \label{tab:curlyU_combined}
  \small
  \begin{tabular}{@{}crrrrr@{}}
    \toprule
    \multicolumn{6}{c}{\textbf{ $\mathcal{U}_{iijj}\left(i\Omega_{n}=0\right)$}} \\
     \hline
    Orbital & 1      & 2      & 3      & 4      & 5      \\
     \hline
    1       & {1.0831} & {0.9967} & {0.9967} & 0.9652 & 0.9652 \\
     \hline
    2       & {0.9967} & {1.2146} & {1.0680} & 0.9707 & 0.9707 \\
     \hline
    3       & {0.9967} & {1.0680} & {1.2146} & 0.9707 & 0.9707 \\
     \hline
    4       & 0.9652 & 0.9707 & 0.9707 & {0.3935} & {0.2423} \\
     \hline
    5       & 0.9652 & 0.9707 & 0.9707 & {0.2423} & {0.3935} \\
    \bottomrule
  \end{tabular}
\end{table}

\subsection{DMRG and TEBD calculation}

To analyze the spectral weight close to the Fermi energy, we perform numerical simulations of an effective 2-orbital chain model using the density matrix renormalization group (DMRG)~\cite{White1992,Schollwock2011} and time evolving block decimation (TEBD)~\cite{Vidal2004} methods. These techniques represent quantum many-body states as matrix product states (MPSs) and can provide highly accurate correlation functions of 1D systems. The precision is controlled by the bond dimension $\chi$ of the MPS. Since the computational cost is proportional to $(\chi d)^{3}$, where $d$ is the Hilbert space dimension of a single site, the calculation becomes significantly heavier as the number of orbitals increases. Hence, it is necessary to downfold the original five-orbital Hamiltonian to an effective model with fewer degrees of freedom.

\begin{figure*}[htp!]
\includegraphics[clip,width=0.8\paperwidth,angle=0]{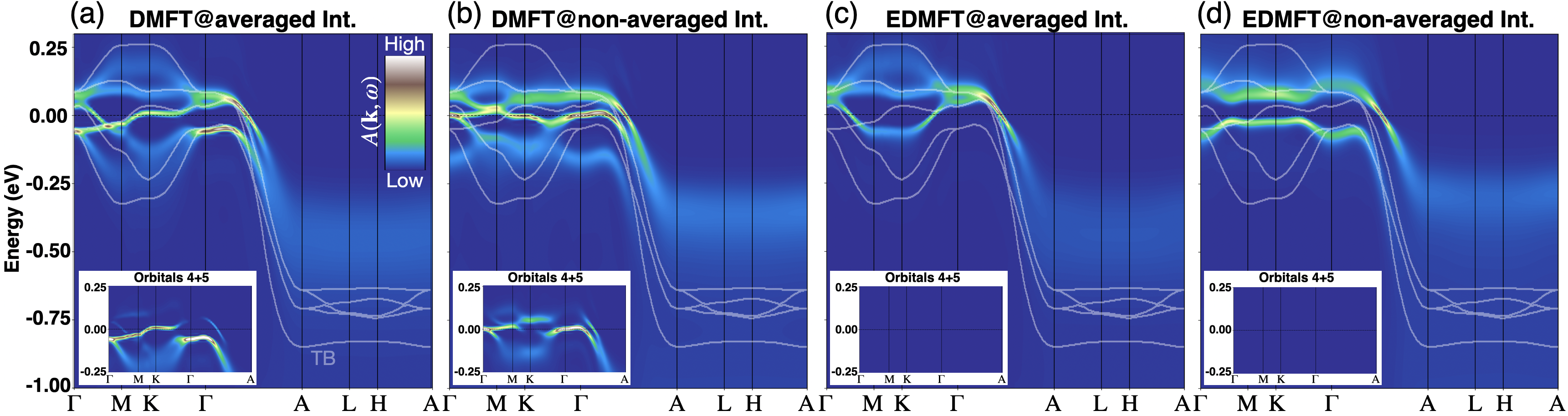}
\caption{The {\bf k}-resolved spectral function $A({\bf k},\omega)$ calculated within (a) DMFT with averaged interaction, (b) DMFT with non-averaged interaction, (c) EDMFT with averaged interaction and (d) EDMFT with non-averaged interaction. In all cases, $V\ne0$, $J_s=J_p=0$. 
In all panels, we overlay the noninteracting tight-binding (TB) bands for comparison. The insets show the low-energy spectral weight of pseudo Cr \#2 (orbitals 4 and 5).} 
\label{fig:dmft_vs_edmft}
\end{figure*}

The EDMFT analysis shows that the orbitals of pseudo-Cr\#2 are almost fully occupied, while two orbitals of pseudo-Cr\#1 are close to half filling ($n_{\alpha,\sigma}=0.60$). This motivates the formulation of an effective two-orbital chain model representing this almost half-filled submanifold of orbitals. The hopping along the chain is orbital diagonal with amplitude $t_\text{chain}$ and for the interaction term we primarily use the form of Eq.~\eqref{eq:Hint_symm}, but without the spin-flip and pair-hopping terms and with $V=0$:
\begin{align}
H_\text{int}=\sum_i \bigg[
&U (n_{i1\uparrow}n_{i1\downarrow}+n_{i2\uparrow}n_{i2\downarrow})
\nonumber\\
&+(U-2J)(n_{i1\uparrow}n_{i2\downarrow}+n_{i1\downarrow}n_{i2\uparrow})
\nonumber\\
&+(U-3J)(n_{i1\uparrow}n_{i2\uparrow}+n_{i1\downarrow}n_{i2\downarrow})
\bigg].
\label{eq:TwoOrbitalModel}
\end{align}
Some calculations additionally consider a nearest-neighbor density-density interaction $V$. 
We study this effective model by DMRG and TEBD with the bond dimension $\chi=100$. The electron number density is fixed to 2.4 per site. To lower the computation cost, we reduce the Hilbert space dimension by considering the conservation of the particle number $\sum_i n_{i\alpha\sigma}$ ($\alpha=1,2$ and $\sigma=\uparrow,\downarrow$) for each component. We first obtain the ground state by DMRG and then calculate the retarded Green's function 
\begin{align}
 G^{\mathrm{R}}(t,r)=-i\theta(t) \sum_{\alpha\sigma}
   \braket{\{c_{r\alpha\sigma}(t),c_{0\alpha\sigma}^{\dagger}\}},
\end{align}
 by TEBD, with $\theta(t)$ the step function. The TEBD calculation is performed on the time interval $0\leq t\leq \mathcal{T}$ with $\mathcal{T}=80 \; \mathrm{eV}^{-1}$. The spectral function is calculated through the Fourier transformation of the retarded Green's function 
\begin{align}
 A(\omega,q)=&-\frac{1}{\pi} \mathrm{Im} \int_{-\infty}^{\infty}dt
  \sum_{r}
 e^{i(\omega t - qr)}
    G^{\mathrm{R}}(t,r)
    \nonumber\\
    \simeq &-\frac{1}{\pi} \mathrm{Im} \int_{0}^{\mathcal{T}}dt 
    \sum_{r}
    e^{i(\omega t - qr)}
    G^{\mathrm{R}}(t,r).
\end{align}

Note that, in the case of $J=0$, Eq.~\eqref{eq:TwoOrbitalModel} becomes the SU(4) symmetric Hubbard model~\cite{Assaraf1999,LeeAzaria2004}:
\begin{align}
H_\text{int}=\frac{U}{2} \sum_i n_{i,\mathrm{all}}(n_{i,\mathrm{all}} - 1),
\end{align}
where
\begin{align}
n_{i,\mathrm{all}}=
\sum_{\alpha=1,2} \sum_{\sigma=\uparrow,\downarrow} n_{i\alpha\sigma}.
\end{align}
Here the orbital $\alpha=1,2$ and spin $\sigma=\uparrow,\downarrow$ degrees of freedom compositely form the four species of SU(4).

\section{Results}
\label{sec_results}

Both the DMFT and EDMFT calculations are performed at a fixed filling of 8 electrons and at inverse temperature $\beta=100$ eV$^{-1}$ ($T\approx 116$ K).
Section~\ref{subsec_dft+dmft} presents the DFT+DMFT data for the correlated electronic structure and Fermi surface topology, and Sec.~\ref{subsec_dft+edmft} the corresponding results from DFT+EDMFT. A detailed analysis of the underlying band shifts is provided in Appendix~\ref{app_band_shift}.
A two-orbital chain model derived from the DFT+EDMFT bands and effective interactions is subsequently studied by DMRG and analytical methods in Secs.~\ref{subsec_dmrg} and \ref{subsec_ll}.

\begin{figure*}[t]
\includegraphics[clip,width=0.85\paperwidth,angle=0]{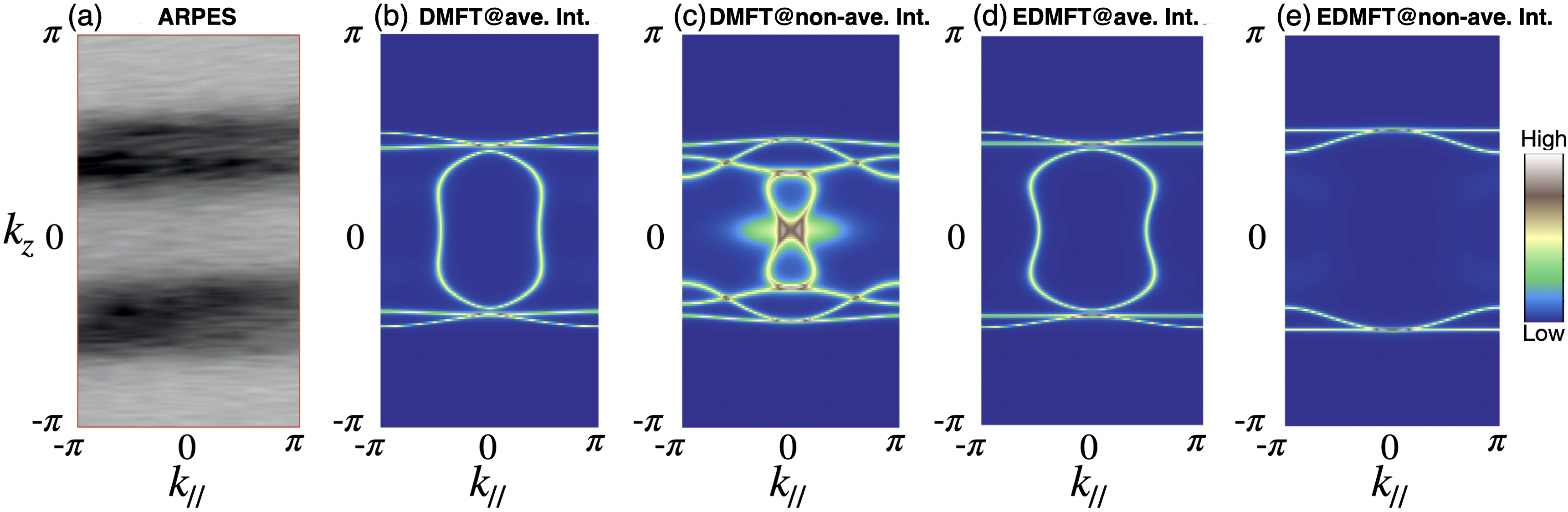}
\caption{Comparison between the Fermi surfaces in the $k_z=0$ plane measured with (a) ARPES [adapted from Ref.~\cite{Watson2017}], and those calculated with a 5-orbital impurity problem, using (b) DMFT with averaged interaction, (c) DMFT with non-averaged interaction, (d) EDMFT with averaged interaction, and (e) EDMFT with non-averaged interaction, respectively. 
All the Fermi surfaces are obtained from $A({\bf k},0)=-\mathrm{Tr\ Im}G({\bf k},\omega=0)/\pi$
with ${\bf k}$ in the $k_x$-$k_z$ plane.
$k_{/\!/}$ is parallel to the $\Gamma-\mathrm{K}$ direction.}
\label{fig:fig_FermiSurface}
\end{figure*}

\subsection{DFT+DMFT results}
\label{subsec_dft+dmft}
We first present the results of the 5-orbital model solved within DFT+DMFT. 
Figure~\ref{fig:dmft_vs_edmft}(a) shows the momentum‐resolved spectral function $A(\mathbf{k},\omega)$ obtained with the averaged interaction. Compared with the DFT bands (eigenvalues of $H_\text{TB}$), $A(\mathbf{k},\omega)$ exhibits moderate renormalization effects. 
We calculate the quasi-particle weights of the bands from the self-energy $\Sigma$ using $Z_\alpha \approx 1/[1-\mathrm{Im}\Sigma_\alpha(i\omega_0)/\omega_0]$, with $\omega_0=\pi/\beta$ the lowest Matsubara frequency.
This yields $Z^{\text{DMFT-ave.}}=\{0.598,0.578,0.578,0.710,0.710\}$, 
showing that the pseudo-Cr \#1 (orbitals 1-3) has  slightly stronger renormalization effects than pseudo-Cr \#2 (orbitals 4-5). The orbitals 4-5 are almost completely filled ($0.963$ electrons per spin and orbital) and hence exhibit weak electronic correlations, even though their $U/W_i$ ratios are larger than for orbitals 1-3. When non-averaged interactions are used in the DMFT calculation, one observes enhanced orbital-dependent renormalizations (Fig.~\ref{fig:dmft_vs_edmft}(b) and inset) with $Z^{\text{DMFT-non ave.}}=\{0.706,0.533,0.533,0.559,0.559\}$.
In this case charge is transferred from pseudo-Cr\#2, whose occupation per spin and orbital drops from $0.963$ to $0.825$, to orbital 1, whose occupation increases from $0.578$ to $0.938$ [see Eq.~\eqref{eq:rho}]. Orbitals 4-5 thus move away from almost complete filling and become as strongly correlated as orbitals 2-3, while the almost filled orbital 1 feels the weakest correlations.

As for the Fermi surfaces, two pockets centering around the $\Gamma=(0,0,0)$ and $\mathrm{K}=(1/3,1/3,0)$ points are present at the DFT level \cite{Watson2017}. However, neither of these two pockets is seen by ARPES, as shown in Fig.~\ref{fig:fig_FermiSurface}(a). 
For both DMFT implementations (averaged vs. non-averaged interactions), the pocket at the $\mathrm{K}$ point is absent (Fig.~\ref{fig:fig_FermiSurface}(b,c)). However, 
a hole pocket still persists around the $\Gamma$-point, which is not consistent with the ARPES measurement. 

These results demonstrate that, while DMFT captures local dynamical correlations, it is insufficient to correctly position the low‐energy Cr $3d$ bands and reproduce the ARPES Fermi surface. As shown in the next section, the failure arises from the neglect 
of the intersite Coulomb interactions $V$ along the ${\bf c}$-direction \footnote{We also tested DMFT calculations with two separate impurity problems for pseudo-Cr \#1 and pseudo-Cr \#2, and a mean-field treatment of the inter-layer interaction $V$ similar to Ref.~\cite{Werner2015}. This also leads to filled \#2 Cr bands and a Fermi surface which is inconsistent with experiment.}. 
Also, it turns out that the details of the interaction matrix matter, and that the symmetrizations used in the definition of the $U$ and $J$ parameters appearing in the interaction Hamiltonian \eqref{eq:Hint_symm}
should be avoided.

\subsection{DFT+EDMFT results}
\label{subsec_dft+edmft}

Applying EDMFT to the same 
five-orbital Wannier Hamiltonian 
with a non-averaged $U$ matrix but no spin-flip and pair-hopping terms
yields the spectral function shown in Fig.~\ref{fig:dmft_vs_edmft}(d). Here, the intra-unit cell $V$ interaction is contained in the impurity problem, while the inter-unit cell interaction enters through the dynamical screening captured by the EDMFT formalism. 
The improved treatment of nonlocal interactions leads to a pronounced narrowing of the quasi‐1D bands and a downward shift of the bands of pseudo-Cr \#2 by approximately $-3$ eV, far below the energy window of Fig.~\ref{fig:dmft_vs_edmft}(d), so that their weight near the Fermi level vanishes (see inset).
The significant feature seen in EDMFT with non-averaged interaction, but not in DMFT, is a splitting of the bands in the $k_z=0$ plane, which removes the electron pockets around the $\Gamma$-point [Fig.~\ref{fig:dmft_vs_edmft}(d)]. 
The resulting Fermi surface, shown  in Fig.~\ref{fig:fig_FermiSurface}(e), is in much better agreement with ARPES.  
This indicates that the effects of nonlocal interactions along the chain direction and dynamical screening are essential for capturing the detailed shape of the Fermi surface.  

It is important to note, though, that reproducing the correct spectral distribution requires retaining the full orbital dependence of the interaction tensor. In a calculation with averaged parameters, even EDMFT incorrectly predicts a Fermi pocket at the $\Gamma$ point (see Fig.~\ref{fig:dmft_vs_edmft}(c) and Fig.~\ref{fig:fig_FermiSurface}(d)). The Fermi surfaces resulting from the two different implementations 
differ not only in the presence or absence of this pocket but also the in-plane dispersion is altered by the interaction averaging.

\begin{figure*}[t]
\includegraphics[clip,width=0.8\paperwidth,angle=0]{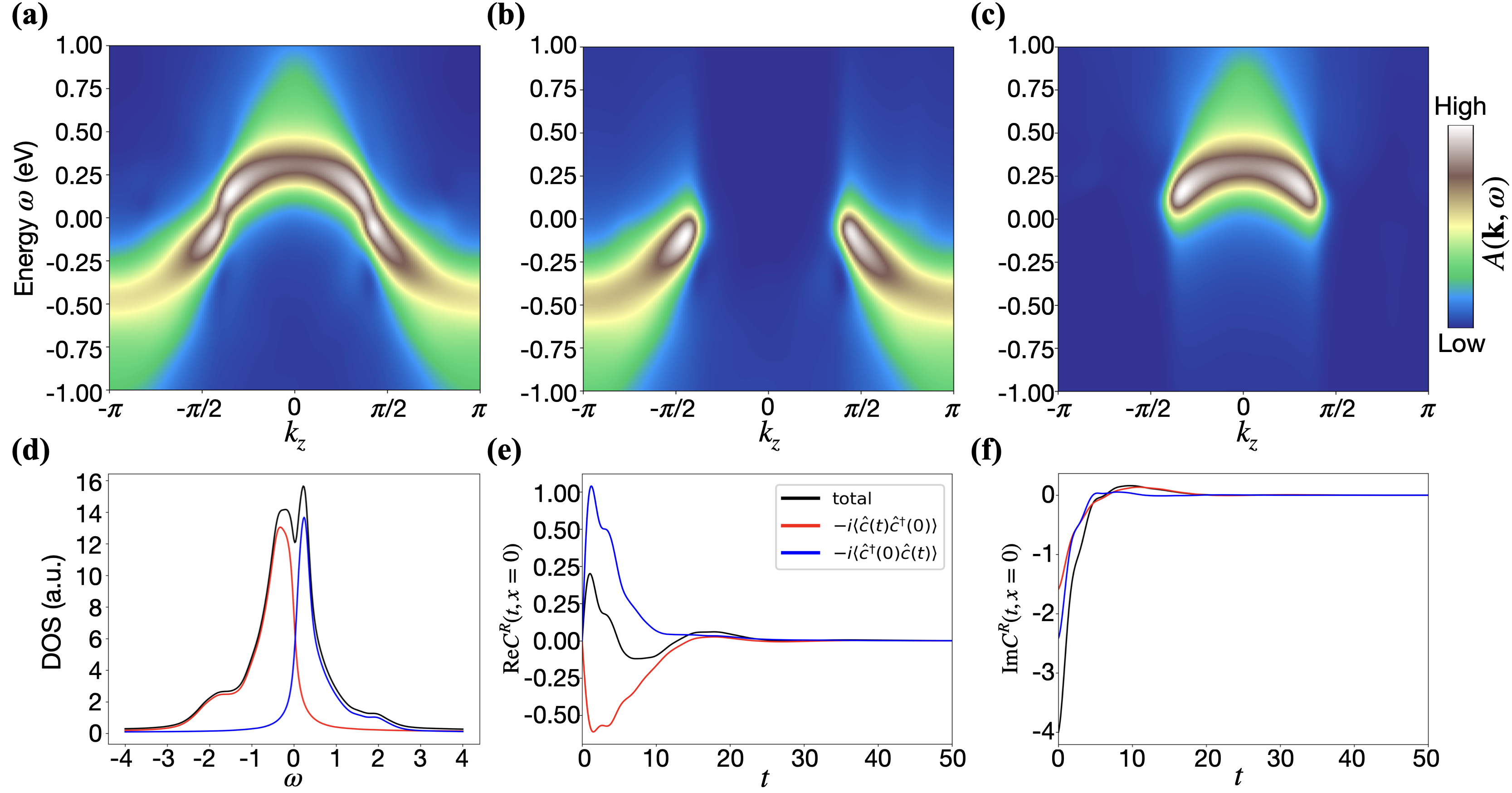}
\caption{Numerical results obtained from the DMRG and TEBD calculations for the two-orbital chain Eq.~\eqref{eq:TwoOrbitalModel} with $t=0.11\;\mathrm{eV}$, $U=1.19\;\mathrm{eV}$, and $J=0.07\;\mathrm{eV}$. The filling is 2.4 particles per site. The bond dimension of the MPS is $\chi=100$ and the time evolution is calculated for the interval $0\leq t\leq \mathcal{T}=80$.  (a-c) $k$-resolved total spectral function, and its occupied and unoccupied parts. (d) Local density of states (black) with electron and hole contributions (red,blue). (e,f) Real and imaginary parts of the retarded Green's function (black) and the electron and hole propagators (red, blue).}
\label{fig:dmrg}
\end{figure*}

\subsection{DMRG results for the two-orbital model}
\label{subsec_dmrg}

While the EDMFT calculation correctly reproduces the topology of the Fermi surface, it fails to capture the experimentally observed power-law suppression of the spectral weight close to the Fermi level. In Ref.~\cite{Watson2017} a roughly linear decrease of the density of states within an energy window of about 20 meV below $E_F$ was reported, and linked to Tomonaga-Luttinger liquid behavior of the quasi-one-dimensional system. To investigate this more quantitatively, we study a two-band model derived from the dispersion and self-consistently determined interaction parameters of the EDMFT simulation. In order to account for the interaction-induced band renormalization, we divide the hoppings extracted from a tight-binding fit to the EDMFT dispersion by $Z^\text{EDMFT}=0.442$ (Eq.~\eqref{eq:z}), which yields $t_\text{chain} = 0.11/Z\approx0.249$. The interaction parameters are taken from Tab.~\ref{tab:curlyU_combined}: $U = 1.21$, and $J = 0.07$. In principle, the fit to the dispersion also produces a next-nearest-neighbor hopping $t_\text{chain}' = -0.02/Z$, which we neglect for simplicity. In the first analysis, we also do not consider any nonlocal interaction $V$. The total filling per site of the two-orbital chain is fixed to that of the nearly half-filled submanifold of pseudo-Cr\#1, $n=2.4$. Figure~\ref{fig:dmrg}(a) plots the momentum-resolved spectral function, obtained with DMRG at $T=0$, while the occupied and unoccupied parts are shown in panels (b) and (c). The local density of states (DOS) in Fig.~\ref{fig:dmrg}(d) more clearly reveals the pseudo-gap-like feature near the Fermi level. In a Tomonaga-Luttinger liquid, the spectral function is expected to decay to zero in a power-law fashion at the Fermi level, but the Fourier transformation on the finite time-interval $\mathcal{T}$ causes a broadening of the peaks by about $(2\pi)/\mathcal{T}$ in $\omega$-space, which is $\mathcal{O}(10^{-1})$ and masks the detailed behavior of the DOS near the Fermi level. Thus, it is difficult to judge whether the system is gapped or not from the DOS spectrum. The bosonized field theory implies that the system is gapless for $J=0$, while the Hund coupling $J\simeq 0.07$ introduces a small gap (see Sec.~\ref{subsec_ll}). However, we numerically confirm below that the gap size is negligibly small and the system essentially behaves like a gapless Tomonaga-Luttinger liquid and shows a power-law decay of the spatial correlation function (Fig.~\ref{fig:Correl_chi}).

\subsection{Tomonaga-Luttinger liquid analysis}
\label{subsec_ll}

Let us analyze the 2-orbital model through a field theory by using the bosonization technique~\cite{Giamarchi2004Book}. First, we start from the SU(4) symmetric case \cite{Assaraf1999,LeeAzaria2004}, by setting $J=0$. The number operator can be expressed in terms of bosonic fields as 
\begin{align}
 \hat{n}_{j,\alpha,\sigma}
   =n_{0}- \frac{1}{\pi} \partial_{x} \phi_{\alpha,\sigma}(x) + c_{1}
   \left[e^{i(2k_{\mathrm{F}}x-2\phi_{\alpha,\sigma}(x))}
         +\mathrm{h.c.}\right],
\end{align}
where $\alpha=1,2$ is the orbital index, $\sigma=\uparrow,\downarrow$ is the spin index, $x=ja$ ($a$ is the lattice constant), $k_{\mathrm{F}}$ is the Fermi wave number, and $c_{1}$ is a constant of the order of $1/(2\pi a)$. The total charge sector is defined as the summation over the four components,
\begin{align}
 \hat{n}_{j} \equiv &
 \sum_{\alpha,\sigma}\hat{n}_{j,\alpha,\sigma}
 \nonumber\\
   =& \, 4n_{0}- \frac{1}{\pi} \sum_{\alpha,\sigma}
   \partial_{x} \phi_{\alpha,\sigma}(x)
   \nonumber\\
   &+ c_{1}\Big[e^{2ik_{\mathrm{F}}x} \sum_{\alpha,\sigma}e^{-2i\phi_{\alpha,\sigma}(x)}+\text{h.c.}\Big]
\end{align}
and we may introduce the total charge field
\begin{align}
 \Phi_{\mathrm{c}}(x) \equiv 
 \frac{1}{2}(\phi_{1,\uparrow}+\phi_{1,\downarrow}+\phi_{2,\uparrow}+\phi_{2,\downarrow}).
\end{align}
The other three components correspond to the spin part $\Phi_{\mathrm{s},\mu}(x)$ ($\mu=1,2,3$). Thus, the original fields transform into the new fields as
\begin{align}
 \phi_{\alpha,\sigma}(x)
  =\frac{1}{2}\Phi_{\mathrm{c}}(x)
   +\sum_{\mu} w_{\alpha,\sigma,\mu}
   \Phi_{\mathrm{s},\mu}(x),
\label{eq:phi_expression}
\end{align}
where the $w_{\alpha,\sigma,\mu}$ are constants characterizing the transformation. The total charge operator becomes 
\begin{align}
 \hat{n}_{j}=&\,4n_{0}-\frac{2}{\pi}\partial_{x}\Phi_{\mathrm{c}}(x)
\nonumber\\
 &+c_{1}\left[e^{2ik_{\mathrm{F}}x-i\Phi_{\mathrm{c}}(x)}\sum_{\alpha,\sigma}e^{-2i\sum_{\mu} w_{\alpha,\sigma,\mu}
   \Phi_{\mathrm{s},\mu}(x)}+\text{h.c.}\right].
   \label{eq:SUN_charge_field}
\end{align}

Next, we investigate the behavior of spatial correlations $\braket{\hat{n}_{j}\hat{n}_{0}}$. From the bosonization formula Eq.~\eqref{eq:SUN_charge_field}, the smooth part of the correlation function $\braket{\hat{n}_{j}\hat{n}_{0}}$ becomes 
\begin{align}
 \frac{4}{\pi^{2}}
  \braket{\partial_{x} \Phi_{\mathrm{c}}(x) \partial_{x} \Phi_{\mathrm{c}}(0)}
 =-\frac{2K_{\mathrm{c}}}{\pi^{2} x^{2}},
\end{align}
where we used that $\braket{\partial_{x}\Phi_{\mathrm{c}}(x)\partial_{x}\Phi_{\mathrm{c}}(0)}=-K_{\mathrm{c}}/(2x^{2})$
for the Hamiltonian \cite{Giamarchi2004Book}
\begin{align}
 H_{\mathrm{c}}=\frac{u_{\mathrm{c}}}{2\pi}
  \int dx \left[K_{\mathrm{c}}^{-1}(\partial_{x} \Phi_{\mathrm{c}})^{2}
  +K_{\mathrm{c}}(\partial_{x} \Theta_{\mathrm{c}})^{2}\right],
\end{align}
where $\partial_{x} \Theta_{\mathrm{c}}$ is the conjugate momentum field of $\Phi_{\mathrm{c}}$. 
$K_{\mathrm{c}}$ is a dimensionless number (Tomonaga-Luttinger liquid (TLL) parameter) depending on the interaction. $K_{\mathrm{c}} = 1$ for a non-interacting system and $K_{\mathrm{c}} < 1$ for repulsive interactions. 
The oscillating part with $2k_{\mathrm{F}}$ is the product of the charge component $e^{-i\Phi_{\mathrm{c}}}$ and the spin component $e^{-2i\sum_{\mu} w_{\alpha,\sigma,\mu} \Phi_{\mathrm{s},\mu}(x)}$. The charge component gives the correlation $\braket{e^{i\Phi_{\mathrm{c}}(x)}e^{-i\Phi_{\mathrm{c}}(0)}}\sim x^{-K_{\mathrm{c}}/2}$. For the spin components, the TLL parameter is $K_{\mathrm{s}}=1$ due to the SU(4) symmetry of the system \cite{Assaraf1999,LeeAzaria2004}. 
The corresponding part of the correlation is thus given by $\braket{e^{-2i\sum_{\mu} w_{\alpha,\sigma,\mu} \Phi_{\mathrm{s},\mu}(x)}e^{-2i\sum_{\mu} w_{\alpha,\sigma,\mu} \Phi_{\mathrm{s},\mu}(0)}} \sim x^{-2\sum_{\mu}w_{\alpha,\sigma,\mu}^{2}}=x^{-3/2}$ $\big(\sum_{\mu}w_{\alpha,\sigma,\mu}^{2}=3/4\big)$.  
Hence, the decay of the $2k_{\mathrm{F}}$ oscillating part is $x^{-(K_{\mathrm{c}}+3)/2}$. 
Note that for the noninteracting case $K_{\mathrm{c}} = 1$ one recovers a decay 
in $1/x^2$ of the oscillating part, as expected.
The correlation function can thus be represented as 
\begin{align}
 \braket{\hat{n}_{j}\hat{n}_{0}}-\braket{\hat{n}_{j}}\braket{\hat{n}_{0}}
\simeq
  -\frac{2K_{\mathrm{c}}}{\pi^{2}} \frac{1}{x^{2}}
  +C\frac{\cos(2k_{\mathrm{F}}x)}{x^{(K_{\mathrm{c}}+3)/2}}+\cdots.
\label{eq:nnCorreal_bosonized}
\end{align}

We are interested in the behavior of the local density of states. The local single-particle Green's function is given by  
\begin{align}
 &G_{\alpha,\sigma}(\tau,x=0)
 \nonumber\\
  &=\braket{\psi_{\alpha,\sigma}^{\mathrm{R}}(\tau,0) \psi_{\alpha,\sigma}^{\mathrm{R}\dagger}(0,0)}
  +\braket{\psi_{\alpha,\sigma}^{\mathrm{L}}(\tau,0) \psi_{\alpha,\sigma}^{\mathrm{L}\dagger}(0,0)},
\end{align}
where $\psi_{\alpha,\sigma}^{\mathrm{R}}$ and $\psi_{\alpha,\sigma}^{\mathrm{L}}$ are field annihilation operators for right and left movers. Since the two terms give the same exponent, we focus on the right mover term. The right mover can be represented by bosonic fields as \cite{Giamarchi2004Book}
\begin{align}
 \psi_{\alpha,\sigma}^{\mathrm{R}}(\tau,x)
  \propto \exp \left[-i(\phi_{\alpha,\sigma}(\tau,x)
    -\theta_{\alpha,\sigma}(\tau,x))\right].
\end{align}
The $\phi$ and $\theta$ fields can be decomposed in the same way as for Eq.~\eqref{eq:phi_expression}:
\begin{align}
 \phi_{\alpha,\sigma}(\tau,x)
 =&\frac{1}{2}\Phi_{\mathrm{c}}(\tau,x)
   +\Phi_{\mathrm{s},\alpha,\sigma}(\tau,x),
\\
 \theta_{\alpha,\sigma}(\tau,x)
 =&\frac{1}{2}\Theta_{\mathrm{c}}(\tau,x)
   +\Theta_{\mathrm{s},\alpha,\sigma}(\tau,x).
\end{align}
We use the abbreviation $\Phi_{\mathrm{s},\alpha,\sigma}=\sum_{\mu} w_{\alpha,\sigma,\mu}\Phi_{\mathrm{s},\mu}$ and $\Theta_{\mathrm{s},\alpha,\sigma}=\sum_{\mu} w_{\alpha,\sigma,\mu}'\Theta_{\mathrm{s},\mu}$ hereafter. Since the charge and spin parts of the Hamiltonian are independent, the Green's function can be factorized into the charge and spin parts as 
\begin{align}
 &\braket{\psi_{\alpha,\sigma}^{\mathrm{R}}(\tau,x)\psi_{\alpha,\sigma}^{\mathrm{R}\dagger}(0,0)}
 =\braket{e^{-\frac{i}{2}(\Phi_{\mathrm{c}}-\Theta_{\mathrm{c}})(\tau,x)}e^{\frac{i}{2}(\Phi_{\mathrm{c}}-\Theta_{\mathrm{c}})(0,0)}}
\nonumber\\
 &\quad\quad\times \braket{e^{-i(\Phi_{\mathrm{s},\alpha,\sigma}-\Theta_{\mathrm{s},\alpha,\sigma})(\tau,x)}e^{i(\Phi_{\mathrm{s},\alpha,\sigma}-\Theta_{\mathrm{s},\alpha,\sigma})(0,0)}}.
\end{align}

We first evaluate the charge part of the correlation and divide the fields into independent chiral sectors as 
\begin{align}
 \tilde{\Phi}_{\mathrm{c},+}
 =\Phi_{\mathrm{c}}+K_{\mathrm{c}}\Theta_{\mathrm{c}},\quad
 \tilde{\Phi}_{\mathrm{c},-}
 =\Phi_c-K_{\mathrm{c}}\Theta_{\mathrm{c}}.
\end{align}
Since
\begin{align}
 \Phi_{\mathrm{c}}-\Theta_{\mathrm{c}}
  =a_{+}\tilde{\Phi}_{\mathrm{c},+}
  +a_{-}\tilde{\Phi}_{\mathrm{c},-}
\end{align}
with 
\begin{align}
 a_{+}=\frac{1}{2}
  \left(1-\frac{1}{K_{\mathrm{c}}}\right),\quad
 a_{-}=\frac{1}{2}
  \left(1+\frac{1}{K_{\mathrm{c}}}\right),
\end{align}
we obtain 
\begin{align}
 &\braket{e^{-\frac{i}{2}(\Phi_{\mathrm{c}}-\Theta_{\mathrm{c}})(\tau,x)}e^{\frac{i}{2}(\Phi_{\mathrm{c}}-\Theta_{\mathrm{c}})(0,0)}}
 =\nonumber\\
 &\braket{e^{-\frac{i}{2}a_{+}\tilde{\Phi}_{\mathrm{c},+}(\tau,x)}e^{\frac{i}{2}a_{+}\tilde{\Phi}_{\mathrm{c},+}(0,0)}}
 \braket{e^{-\frac{i}{2}a_{-}\tilde{\Phi}_{\mathrm{c},-}(\tau,x)}e^{\frac{i}{2}a_{-}\tilde{\Phi}_{\mathrm{c},-}(0,0)}}
 \nonumber\\
 &\sim \left(\frac{1}{x-iu_{\mathrm{c}}\tau}\right)^{a_{+}^{2}K_{\mathrm{c}}/4}
  \left(\frac{1}{x+iu_{\mathrm{c}}\tau}\right)^{a_{-}^{2}K_{\mathrm{c}}/4}.
\end{align}
Thus, 
\begin{align}
 &\braket{e^{-\frac{i}{2}(\Phi_{\mathrm{c}}-\Theta_{\mathrm{c}})(\tau,0)}e^{\frac{i}{2}(\Phi_{\mathrm{c}}-\Theta_{\mathrm{c}})(0,0)}}
 \nonumber\\
 &\propto
 \tau^{-\frac{1}{4}(a_{+}^{2}+a_{-}^{2})K_{\mathrm{c}}}
 =\tau^{-\frac{1}{8}(K_{\mathrm{c}}+K_{\mathrm{c}}^{-1})}.
\end{align}
For the spin part, since $K_{\mathrm{s}}=1$ due to the SU(4) symmetry as discussed above,
\begin{align}
 \braket{e^{-i(\Phi_{\mathrm{s},\alpha,\sigma}-\Theta_{\mathrm{s},\alpha,\sigma})(0,\tau)}e^{i(\Phi_{\mathrm{s},\alpha,\sigma}-\Theta_{\mathrm{s},\alpha,\sigma})(0,0)}}
 \propto \tau^{-3/4}.
\end{align}
Therefore 
\begin{align}
 &G_{\alpha,\sigma}(\tau,0)
 \propto
 \tau^{-[\frac{1}{8}(K_{\mathrm{c}}+K_{\mathrm{c}}^{-1})
 +\frac{3}{4}]}.
\end{align}

After the analytic continuation $\tau \to it$, the behavior of the density of states becomes 
\begin{align}
 &\rho(\omega)=-\frac{1}{\pi}\sum_{\alpha,\sigma}\mathrm{Im}\int G_{\alpha,\sigma}^{\mathrm{ret}}(\tau,0) e^{i\omega t}dt
\nonumber\\
 &\propto
 \int t^{-[\frac{1}{8}(K_{\mathrm{c}}+K_{\mathrm{c}}^{-1})
 +\frac{3}{4}]} e^{i\omega t}dt
 \propto \omega^{\frac{1}{8}(K_{\mathrm{c}}+K_{\mathrm{c}}^{-1})-\frac{1}{4}}.
 \label{eq:DOS_bosonized}
\end{align}

\begin{figure}[t]
\centering
\includegraphics[width=0.95\columnwidth]{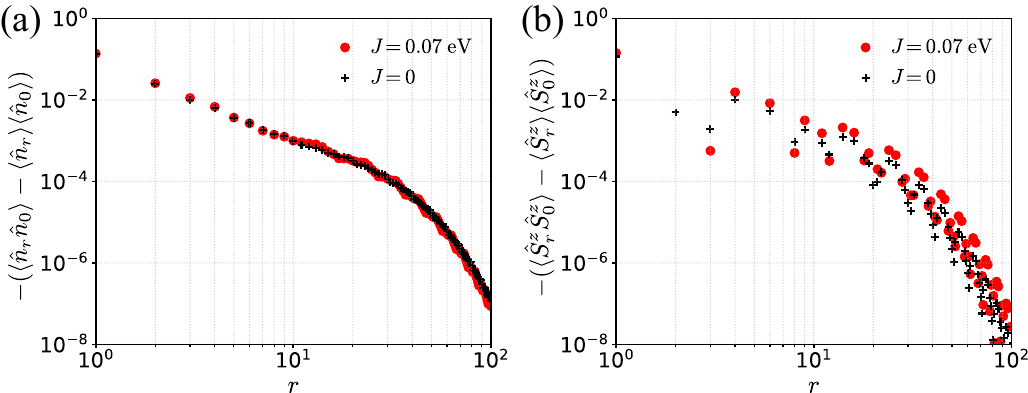}
\caption{Comparison of the DMRG spatial correlation functions (a) $-(\braket{\hat{n}_{r}\hat{n}_{0}}-\braket{\hat{n}_{r}}\braket{\hat{n}_{0}})$ and (b) $-(\braket{\hat{S}_{r}^{z}\hat{S}_{0}^{z}}-\braket{\hat{S}_{r}^{z}}\braket{\hat{S}_{0}^{z}})$ for the model with $J=0$ eV and $J=0.07$ eV.}
\label{fig:Correl_J}
\end{figure}
The exponent $0$ corresponding to the noninteracting case leads to the usual jump in the density of states at $\omega =0$, while any other value of $K_{\mathrm{c}}$ leads to a vanishing of the single-particle density of states when $\omega \to 0$.

The $J$ term in Eq.~\eqref{eq:TwoOrbitalModel}, which is related to Hund's coupling, breaks the SU(4) symmetry of the system, and introduces relevant terms in the spin sector that open a gap. However, since $J$ is much smaller than $t$ and $U$, the induced gap is negligibly small. In Fig.~\ref{fig:Correl_J}, we compare the spatial correlations $-(\braket{\hat{n}_{r}\hat{n}_{0}}-\braket{\hat{n}_{r}}\braket{\hat{n}_{0}})$ and $-(\braket{\hat{S}_{r}^{z}\hat{S}_{0}^{z}}-\braket{\hat{S}_{r}^{z}}\braket{\hat{S}_{0}^{z}})$ calculated by DMRG for the model with $J=0$ eV and $J=0.07$ eV. 
It is seen that the difference between the $J=0$ eV and $J=0.07$ eV curves is very small for both correlations.

\begin{figure}[t]
\centering
\includegraphics[width=0.95\columnwidth]{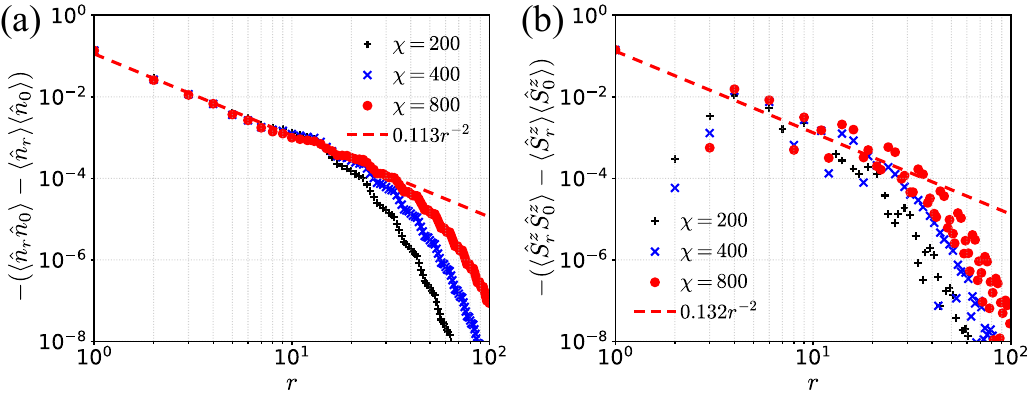}
\caption{DMRG results for the spatial correlation (a) $-(\braket{\hat{n}_{r}\hat{n}_{0}}-\braket{\hat{n}_{r}}\braket{\hat{n}_{0}})$ and (b) $-(\braket{\hat{S}_{r}^{z}\hat{S}_{0}^{z}}-\braket{\hat{S}_{r}^{z}}\braket{\hat{S}_{0}^{z}})$ calculated with different bond dimensions $\chi=200,400,800$. The dashed lines show the fitting of the data by the power law $(\mathrm{const.}) r^{-2}$.}
\label{fig:Correl_chi}
\end{figure}

\begin{figure}[t]
\centering
\includegraphics[width=0.95\columnwidth]{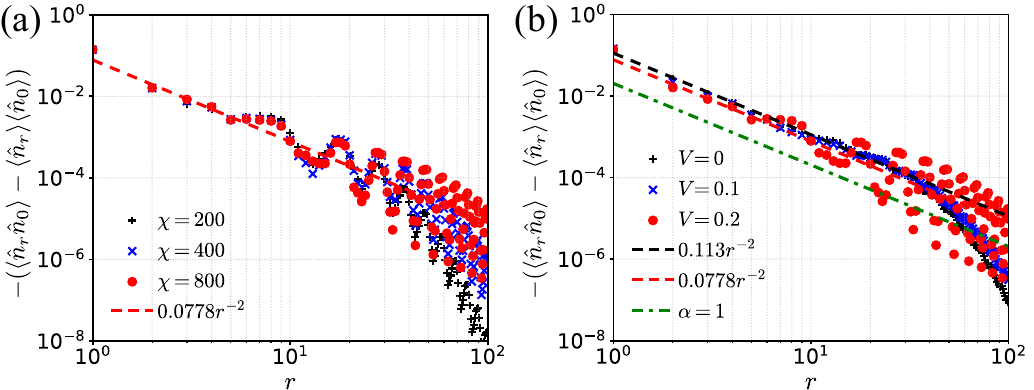}
\caption{DMRG results for (a) the spatial correlation $-(\braket{\hat{n}_{r}\hat{n}_{0}}-\braket{\hat{n}_{r}}\braket{\hat{n}_{0}})$ of the $U$-$V$ model with $V=0.2$, calculated with different bond dimensions $\chi=200,400,800$. (b) The comparison of $-(\braket{\hat{n}_{r}\hat{n}_{0}}-\braket{\hat{n}_{r}}\braket{\hat{n}_{0}})$ for the $U$-$V$ model with $V=0,0.1,0.2$ and $\chi=800$. The dashed lines $0.113r^{-2}$ and $0.0778r^{-2}$ correspond to the power-law fitting for the $V=0$ and $V=0.2$ data, respectively. The dash-dotted line shows the power-law curve corresponding to $\alpha=1$ (the exponent observed in photoemission experiments). The oscillation seen in the large-$r$ region corresponds to the second term of the right-hand side of Eq.~\eqref{eq:nnCorreal_bosonized}.}
\label{fig:UVmodel_nncorreal}
\end{figure}

The spatial correlations $-(\braket{\hat{n}_{r}\hat{n}_{0}}-\braket{\hat{n}_{r}}\braket{\hat{n}_{0}})$ and $-(\braket{\hat{S}_{r}^{z}\hat{S}_{0}^{z}}-\braket{\hat{S}_{r}^{z}}\braket{\hat{S}_{0}^{z}})$ from DMRG with $J=0.07$ eV are plotted for various bond dimensions $\chi$ in Fig.~\ref{fig:Correl_chi}. The calculation becomes more precise as $\chi$ increases. Comparing the numerical result of $-(\braket{\hat{n}_{r}\hat{n}_{0}}-\braket{\hat{n}_{r}}\braket{\hat{n}_{0}})$ with Eq.~\eqref{eq:nnCorreal_bosonized}, we obtain $K_{\mathrm{c}} \simeq 0.56$. Then, from Eq.~\eqref{eq:DOS_bosonized}, the exponent of the power law behavior in the DOS near the Fermi surface ($\rho(\omega) \propto \omega^{\alpha}$) is estimated to be 
\begin{align}
 \alpha=\frac{1}{8}(K_{\mathrm{c}}+K_{\mathrm{c}}^{-1})-\frac{1}{4}\simeq 0.04.
\end{align}
This value is inconsistent with, and much smaller than, the experimental result from photoemission, $\alpha \simeq 1$~\cite{Watson2017}. Such a value would correspond to a charge TLL parameter
$K_{\mathrm{c}} \simeq 0.10$, much smaller than the $K_c$ obtained from the two-orbital model Eq.~\eqref{eq:TwoOrbitalModel}. 

To investigate the cause of this deviation, we add the nearest-neighbor interaction term $V \sum_{i\alpha}(n_{i\alpha\uparrow}+n_{i\alpha\downarrow})(n_{i+1\alpha\uparrow}+n_{i+1\alpha\downarrow})$ to Eq.~\eqref{eq:TwoOrbitalModel} and calculate the spatial correlation function of this $U$-$V$ model by DMRG. The result is shown in Fig.~\ref{fig:UVmodel_nncorreal}. With increasing bond dimension $\chi$, the correlation function becomes more precise and approaches the power-law behavior, similarly as in the $V=0$ case. As one can see from Fig.~\ref{fig:UVmodel_nncorreal}(b), the prefactor of the $r^{-2}$ power-law decreases with increasing $V$, which implies a decrease of $K_{\mathrm{c}}$ [Eq.~\eqref{eq:nnCorreal_bosonized}]. For $V=0.2$, $K_{\mathrm{c}}$ becomes 0.384. It is known that $K_{\mathrm{c}}$ decreases by including even longer-range interactions~\cite{Schulz1983,Capponi2000}, and the exponent $\alpha$ of the local spectral function will become closer to the experimental value for the long-range interacting model. Longer range interactions could thus be a route to reconcile the TLL interpretation with the observed spectral density. Note that such a small charge TLL parameter would also have important consequences for other observables, such as the optical conductivity of the material. 

\section{Summary}
\label{sec_conclusions}

We analyzed the correlated electronic structure of K$_2$Cr$_3$As$_3$ by constructing an {\it ab initio} 5-band extended Hubbard model with realistic Coulomb interaction parameters. 
This model involves extended molecular-like orbitals, which results in a strong nearest-neighbor nonlocal interaction $V$ comparable to the intra-orbital local interaction $U$, and a small Hund coupling $J$. 
We also showed that the material  
has a strong layer differentiation, with the middle Cr layer lying lower in the crystal field.

Our combined DFT+DMFT and DFT+EDMFT analysis demonstrated that only a fully dynamical treatment of both on‐site and nonlocal Coulomb interactions using the non-symmetrized interaction tensor captures the experimental Fermi surface topology of K$_2$Cr$_3$As$_3$. 
The orbitals of the middle Cr-trimer 
become band insulating, whereas the states of the 
bottom Cr trimer remain itinerant and dominate the electronic 1D-like transport. 
 
Focusing on the two degenerate orbitals closest to half-filling, we derived an effective 1D two-orbital Hubbard model, which was solved with DMRG and TEBD. For $J=0$, this model has an SU(4) symmetry and a gapless spectrum, which vanishes in a power-law fashion near the Fermi level. For the (small) realistic value of $J$, the spectrum should be gapped, but the gap is too small to be numerically detectable. While this qualitative result is consistent with the photoemission data, the exponent $\alpha\approx 1$ of the density of states could not be reproduced by our calculations with purely local interactions. The introduction of a nearest-neighbor $V$ shifts the measured exponents toward the experimental value, although for $V=0.2$~eV, the deviations remain large. Longer-range interactions, which are expected to be substantial in this system with molecular-like orbitals, would be needed to reproduce a Luttinger-liquid behavior closer to the experimental value. Together with the EDMFT results on the band splitting and Fermi surface, these results show that nonlocal interactions play a crucial role in shaping  the low-energy electronic structure of the quasi-1D compound K$_2$Cr$_3$As$_3$. 

The data presented in this work can be downloaded from  
\href{https://zenodo.org/records/24872652}{Zenodo}.

{\it Acknowledgements. ---}\
We thank Giuseppe Cuono for the discussion on the model Hamiltonian. CY acknowledges support from  the Guangdong Major Project of Basic Research (Grant No. 2025B0303000004), the National Natural
Science Foundation of China (12474231), and the Guangdong Provincial Quantum Science Strategic Initiative (Grant Nos. GDZX2401004 and GDZX2501001-1). ST acknowledges the support from JSPS KAKENHI (Grants Nos. JP24K06891, JP24H00191, and JP26K00662). This work was also supported in part by the Swiss National Science Foundation under grant number 200020-219400 and via NCCR Marvel.

\appendix
\section{Tight-binding parameters}
\label{sec:App-A}
Tables~\ref{tab:t000}, \ref{tab:t100}, \ref{tab:t010}, \ref{tab:t110}, \ref{tab:t001}, \ref{tab:t002}, \ref{tab:t003}, and~\ref{tab:t004} list the hopping parameters
$t_{\alpha,\beta}^{(l,m,n)} \equiv \langle \mathbf{0},\alpha | H_{\mathrm{TB}} | \mathbf{R}_{lmn},\beta \rangle$.
Here, $\alpha$ and $\beta$ run over the five MLWFs, and ${\bf R}_{lmn}=l{\bf a}+m{\bf b}+n{\bf c}$ denotes the lattice vectors. For clarity, entries with $|t_{\alpha,\beta}^{(l,m,n)}| < 0.005\,\mathrm{eV}$ are shown as zero in the tables. We retain all nonzero hopping parameters in our DMFT and EDMFT calculations.
The primitive lattice vectors are ${\bf a}_1=(\mathrm{a}, 0,0)$, ${\bf b}=(-\mathrm{a}/2, \sqrt{3}\mathrm{a}/2,0)$, and ${\bf c}_1=(0,0,\mathrm{c})$, where $\mathrm{a}$ = 9.98 $\mathrm{\AA}$ and $\mathrm{c}$ = 4.23 $\mathrm{\AA}$.   Notice that we list $|t_{a,b}^{(\mp 1,\mp1,0)}|$ in Tab.~\ref{tab:t110}, but not $|t_{a,b}^{(\mp 1,\pm1,0)}|$, as all their magnitudes are smaller than 0.0007 eV. 

\begin{table}[t]
\centering
\caption{$t_{a,b}^{(0,0,0)}$}
\label{tab:t000}
\begin{tabular}{lrrrrr}
\toprule
 & 1 & 2 & 3 & 4 & 5  \\
\midrule
1 & -0.222 & 0 & 0 & 0 & 0  \\
\hline
2 & 0 & -0.255 & 0 & 0.012 & 0  \\
\hline
3 & 0 & 0 & -0.255 & 0 & 0.012  \\
\hline
4 & 0 & 0.012 & 0 & -0.305 & 0  \\
\hline
5 & 0 & 0 & 0.012 & 0 & -0.305  \\
\bottomrule
\end{tabular}
\end{table}

\begin{table}[t]
\centering
\caption{$t_{a,b}^{(\mp 1,0,0)}$}
\label{tab:t100}
\small
\begin{tabular}{@{}crrrrr@{}}
\multicolumn{6}{c}{$t_{a,b}^{(-1,0,0)}$} \\
\toprule
 & 1 & 2 & 3 & 4 & 5  \\
\midrule
1 & -0.015 & -0.009 & -0.013 & 0 & 0.008  \\
\hline
2 & -0.009 & -0.010 & -0.015 & 0 & 0.006  \\
\hline
3 & 0.013 & 0.015 & 0.028 & 0 & -0.007  \\
\hline
4 & 0 & 0 & 0 & -0.011 & 0.013  \\
\hline
5 & -0.008 & -0.006 & -0.007 & -0.013 & 0.021  \\
\bottomrule
\multicolumn{6}{c}{$t_{a,b}^{(1,0,0)}$} \\
\toprule
 & 1 & 2 & 3 & 4 & 5  \\
\midrule
1 & -0.015 & -0.009 & 0.013 & 0 & -0.008  \\
\hline
2 & -0.009 & -0.010 & 0.015 & 0 & -0.006  \\
\hline
3 & -0.013 & -0.015 & 0.028 & 0 & -0.007  \\
\hline
4 & 0 & 0 & 0 & -0.011 & -0.013  \\
\hline
5 & 0.008 & 0.006 & -0.007 & 0.013 & 0.021  \\
\bottomrule
\end{tabular}
\end{table}

\begin{table}[t]
\centering
\caption{$t_{a,b}^{(0,\mp1,0)}$}
\label{tab:t010}
\small
\begin{tabular}{@{}crrrrr@{}}
\multicolumn{6}{c}{$t_{a,b}^{(0,-1,0)}$} \\
\toprule
 & 1 & 2 & 3 & 4 & 5  \\
\midrule
1 & -0.015 & -0.006 & 0.014 & 0.009 & 0  \\
\hline
2 & 0.015 & 0.019 & -0.032 & -0.010 & 0  \\
\hline
3 & 0 & 0 & 0 & 0 & 0  \\
\hline
4 & 0 & 0 & 0.006 & 0.013 & 0  \\
\hline
5 & 0.008 & 0 & -0.008 & -0.027 & 0  \\
\bottomrule
\multicolumn{6}{c}{$t_{a,b}^{(0,1,0)}$} \\
\toprule
 & 1 & 2 & 3 & 4 & 5  \\
\midrule
1 & -0.015 & 0.015 & 0 & 0 & 0.008  \\
\hline
2 & -0.006 & 0.019 & 0 & 0 & 0  \\
\hline
3 & 0.014 & -0.032 & 0 & 0.006 & -0.008  \\
\hline
4 & 0.009 & -0.010 & 0 & 0.013 & -0.027  \\
\hline
5 & 0 & 0 & 0 & 0 & 0  \\
\bottomrule
\end{tabular}
\end{table}

\begin{table}[t]
\centering
\caption{$t_{a,b}^{(\mp1,\mp1,0)}$}
\label{tab:t110}
\small
\begin{tabular}{@{}crrrrr@{}}
\multicolumn{6}{c}{$t_{a,b}^{(-1,-1,0)}$} \\
\toprule
 & 1 & 2 & 3 & 4 & 5  \\
\midrule
1 & -0.015 & -0.006 & -0.014 & 0.009 & 0  \\
\hline
2 & 0.015 & 0.019 & 0.032 & -0.010 & 0  \\
\hline
3 & 0 & 0 & 0 & 0 & 0  \\
\hline
4 & 0 & 0 & -0.006 & 0.013 & 0  \\
\hline
5 & -0.008 & 0 & -0.008 & 0.027 & 0  \\
\bottomrule
\multicolumn{6}{c}{$t_{a,b}^{(1,1,0)}$} \\
\toprule
 & 1 & 2 & 3 & 4 & 5  \\
\midrule
1 & -0.015 & 0.015 & 0 & 0 & -0.008  \\
\hline
2 & -0.006 & 0.019 & 0 & 0 & 0  \\
\hline
3 & -0.014 & 0.032 & 0 & -0.006 & -0.008  \\
\hline
4 & 0.009 & -0.010 & 0 & 0.013 & 0.027  \\
\hline
5 & 0 & 0 & 0 & 0 & 0  \\
\bottomrule
\end{tabular}
\end{table}

\begin{table}[t]
\centering
\caption{$t_{a,b}^{(0,0,\mp 1)}$}
\label{tab:t001}
\small
\begin{tabular}{@{}crrrrr@{}}
\multicolumn{6}{c}{$t_{a,b}^{(0,0,-1)}$} \\
\toprule
 & 1 & 2 & 3 & 4 & 5  \\
\midrule
1 & 0.272 & 0 & 0 & 0 & 0  \\
\hline
2 & 0 & 0.168 & 0 & 0.012 & 0  \\
\hline
3 & 0 & 0 & 0.168 & 0 & 0.012  \\
\hline
4 & 0 & 0.007 & 0 & 0.157 & 0  \\
\hline
5 & 0 & 0 & 0.007 & 0 & 0.157  \\
\bottomrule
\multicolumn{6}{c}{$t_{a,b}^{(0,0,1)}$} \\
\toprule
 & 1 & 2 & 3 & 4 & 5  \\
\midrule
1 & 0.272 & 0 & 0 & 0 & 0  \\
\hline
2 & 0 & 0.168 & 0 & 0.007 & 0  \\
\hline
3 & 0 & 0 & 0.168 & 0 & 0.007  \\
\hline
4 & 0 & 0.012 & 0 & 0.157 & 0  \\
\hline
5 & 0 & 0 & 0.012 & 0 & 0.157  \\
\bottomrule
\end{tabular}
\end{table}

\begin{table}[t]
\centering
\caption{$t_{a,b}^{(0,0,\mp 2)}$}
\label{tab:t002}
\small
\begin{tabular}{@{}crrrrr@{}}
\multicolumn{6}{c}{$t_{a,b}^{(0,0,-2)}$} \\
\toprule
 & 1 & 2 & 3 & 4 & 5  \\
\midrule
1 & -0.061 & 0 & 0 & 0 & 0  \\
\hline
2 & 0 & -0.041 & 0 & 0.007 & 0  \\
\hline
3 & 0 & 0 & -0.041 & 0 & 0.007  \\
\hline
4 & 0 & 0.015 & 0 & -0.050 & 0  \\
\hline
5 & 0 & 0 & 0.015 & 0 & -0.050  \\
\bottomrule
\multicolumn{6}{c}{$t_{a,b}^{(0,0,2)}$} \\
\toprule
 & 1 & 2 & 3 & 4 & 5  \\
\midrule
1 & -0.061 & 0 & 0 & 0 & 0  \\
\hline
2 & 0 & -0.041 & 0 & 0.015 & 0  \\
\hline
3 & 0 & 0 & -0.041 & 0 & 0.015  \\
\hline
4 & 0 & 0.007 & 0 & -0.050 & 0  \\
\hline
5 & 0 & 0 & 0.007 & 0 & -0.050  \\
\bottomrule
\end{tabular}
\end{table}

\begin{table}[t]
\centering
\caption{$t_{a,b}^{(0,0,\mp 3)}$}
\label{tab:t003}
\small
\begin{tabular}{@{}crrrrr@{}}
\multicolumn{6}{c}{$t_{a,b}^{(0,0,-3)}$} \\
\toprule
 & 1 & 2 & 3 & 4 & 5  \\
\midrule
1 & -0.016 & 0 & 0 & 0 & 0  \\
\hline
2 & 0 & 0 & 0 & 0.015 & 0  \\
\hline
3 & 0 & 0 & 0 & 0 & 0.015  \\
\hline
4 & 0 & 0 & 0 & -0.006 & 0  \\
\hline
5 & 0 & 0 & 0 & 0 & -0.006  \\
\bottomrule
\multicolumn{6}{c}{$t_{a,b}^{(0,0,3)}$} \\
\toprule
 & 1 & 2 & 3 & 4 & 5  \\
\midrule
1 & -0.016 & 0 & 0 & 0 & 0  \\
\hline
2 & 0 & 0 & 0 & 0 & 0  \\
\hline
3 & 0 & 0 & 0 & 0 & 0  \\
\hline
4 & 0 & 0.015 & 0 & -0.006 & 0  \\
\hline
5 & 0 & 0 & 0.015 & 0 & -0.006  \\
\bottomrule
\end{tabular}
\end{table}

\begin{table}[t]
\centering
\caption{$t_{a,b}^{(0,0,\mp 4)}$}
\label{tab:t004}
\begin{tabular}{lrrrrr}
\toprule
 & 1 & 2 & 3 & 4 & 5  \\
\midrule
1 & 0.009 & 0 & 0 & 0 & 0  \\
\hline
2 & 0 & 0 & 0 & 0 & 0  \\
\hline
3 & 0 & 0 & 0 & 0 & 0  \\
\hline
4 & 0 & 0 & 0 & 0 & 0  \\
\hline
5 & 0 & 0 & 0 & 0 & 0  \\
\bottomrule
\end{tabular}
\end{table}

\section{Band alignment and orbital fillings}
\label{app_band_shift}

The occupations per spin and orbital from DFT and from the converged DMFT and EDMFT solutions, with averaged (ave.) and non-averaged (non ave.) interactions, are
\begin{equation}
\begin{aligned}
\label{eq:rho}
\rho_{\sigma}^\text{DFT}&=\left[0.544,\;0.811,\;0.811,\;0.915,\;0.915\right],\\
\rho_{\sigma}^{\text{DMFT-ave.}}&=\left[0.578,\;0.750,\;0.750,\;0.963,\;0.963\right],\\
\rho_{\sigma}^{\text{EDMFT-ave.}}&=\left[0.544,\;0.728,\;0.728,\;1.000,\;1.000\right],\\
\rho_{\sigma}^{\text{DMFT-non ave.}}&=\left[0.938,\;0.707,\;0.707,\;0.825,\;0.825\right],\\
\rho_{\sigma}^{\text{EDMFT-non ave.}}&=\left[0.794,\;0.603,\;0.603,\;1.000,\;1.000\right],
\end{aligned}
\end{equation}
and the corresponding quasi-particle weights are
\begin{equation}
\begin{aligned}
\label{eq:z}
Z^{\text{DMFT-ave.}} &=\left[0.598,\;0.578,\;0.578,\;0.710,\;0.710\right],\\
Z^{\text{EDMFT-ave.}} &=\left[0.576,\;0.549,\;0.549,\;0.962,\;0.962\right],\\
Z^{\text{DMFT-non ave.}} &=\left[0.706,\;0.533,\;0.533,\;0.559,\;0.559\right],\\
Z^{\text{EDMFT-non ave.}} &=\left[0.604,\;0.442,\;0.442,\;0.962,\;0.962\right].
\end{aligned}
\end{equation}
Two trends can be read off from Eq.~\eqref{eq:rho}. First, in both EDMFT calculations the manifold of pseudo-Cr\#2 is completely filled, whereas it remains partially occupied in DMFT. Second, with the non-averaged interaction charge is transferred, within pseudo-Cr\#1, from the degenerate orbitals 2-3 to orbital 1, whereas with the averaged interaction the occupation of orbital 1 stays close to its DFT value. Only the EDMFT calculation with the non-averaged interaction combines both effects, and this is the calculation which reproduces the measured Fermi surface. For this reason, in the remainder of this section DMFT and EDMFT refer to the calculations with the non-averaged interaction, unless stated otherwise.

The redistribution of charge within pseudo-Cr\#1 is controlled by the real part of the impurity self-energy, which defines the frequency-dependent effective splitting between orbital 1 and orbitals 2-3,
\begin{equation}
\label{eq:Delta_eff}
\Delta_1^{\text{eff}}(i\omega_n)=\Delta_1+\mathrm{Re}\,\Sigma_{1}(i\omega_n)-\mathrm{Re}\,\Sigma_{2,3}(i\omega_n),
\end{equation}
with $\Delta_1=0.032$ eV the DFT value. 

\begin{figure}[t]
\centering
\includegraphics[width=1\columnwidth]{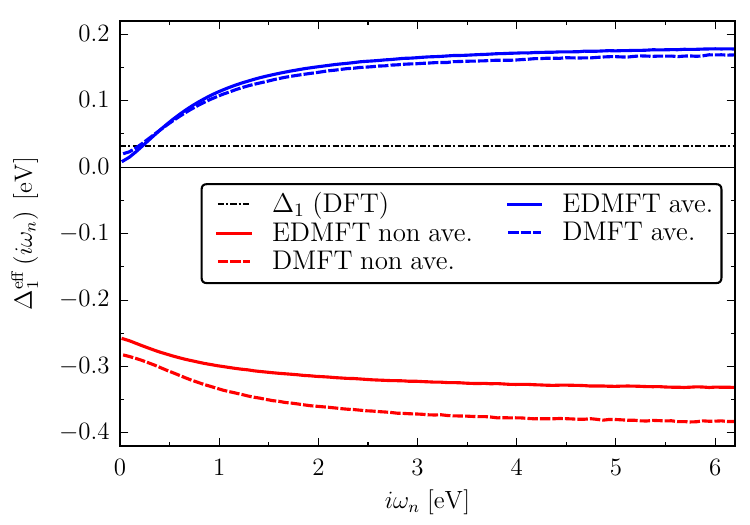}
\caption{Effective splitting $\Delta_1^{\text{eff}}(i\omega_n)$ between orbital 1 and orbitals 2-3 of pseudo-Cr\#1, Eq.~\eqref{eq:Delta_eff}, as a function of Matsubara frequency. Red (blue) lines refer to the non-averaged (averaged) interaction, solid (dashed) lines to EDMFT (DMFT). The dash-dotted line marks the DFT splitting $\Delta_1$. With the non-averaged interaction the splitting is inverted at all frequencies, whereas with the averaged interaction it retains the DFT sign.}
\label{fig:Delta}
\end{figure}

The self-energy inverts and strongly enhances this splitting, as shown in Fig.~\ref{fig:Delta}.  Its high-frequency limit is given by the Hartree-Fock expression $\Sigma^{\text{HF}}_i=U_{iiii}\,n_i+\sum_{j\neq i}(2U_{iijj}-U_{ijji})\,n_j$, with $n_j$ the occupations of Eq.~\eqref{eq:rho}. In DMFT the interaction elements entering $\Sigma^{\text{HF}}$ are the bare ones of Tab.~\ref{tab:U_combined}, while in EDMFT the density-density elements $U_{iijj}$ are replaced by the static limit of the effective interaction, $\mathcal{U}_{iijj}(i\Omega_n=0)$, listed in Tab.~\ref{tab:curlyU_combined}. The elements involving the orbitals of pseudo-Cr\#1 are unscreened and coincide in the two cases, so that the following discussion applies to both schemes (the interaction among the orbitals of pseudo-Cr\#2 is instead strongly reduced in EDMFT, as discussed later in this section). Since the factors $2U_{iijj}-U_{ijji}$ in $\Sigma^{\text{HF}}$ are larger than the diagonal ones, $U_{iiii}$, for both the averaged and the non-averaged interaction, an imbalance in the occupations lowers the potential of the more occupied orbitals.
However, the averaged and non-averaged interactions have opposite resulting effects. 
For the averaged interaction, 
orbital 1, which is the less occupied one in DFT, is pushed further up, and the splitting in the infinite-frequency limit, $\Delta_1^{\text{eff}}(\infty)$, has the same sign as the DFT splitting $\Delta_1$. For the non-averaged interaction the effect is orbital dependent, since the more extended orbital 1 is less repelled by the charge in orbitals 2-3 than these orbitals repel each other [Tab.~\ref{tab:U_combined}(b)]. Evaluated at the DFT occupations, the Hartree-Fock term then compensates the DFT splitting, $\Delta_1^{\text{eff}}(\infty)\approx 0$, and the self-consistent transfer of charge into orbital 1 reverses the level order. These considerations hold in the infinite-frequency limit, where the self-energy reduces to the Hartree-Fock term. At low frequency, dynamical correlations reduce the magnitude of the splitting without changing its sign (Fig.~\ref{fig:Delta}):
{\small
\begin{align*}
\Delta_{1}^{\text{eff}}(0) & =+0.01\left(+0.02\right) & \Delta_{1}^{\text{eff}}(\infty) & =+0.18\left(+0.17\right) & \mathrm{ave.,}\\
\Delta_{1}^{\text{eff}}(0) & =-0.26\left(-0.28\right) & \Delta_{1}^{\text{eff}}(\infty) & =-0.34\left(-0.39\right) & \mathrm{non\,ave.,}
\end{align*}
}
where the values, in eV, are given for EDMFT (DMFT) and $\Delta_{1}^{\text{eff}}(0)$ is evaluated at the lowest Matsubara frequency. As a consequence, with the non-averaged interaction the occupation of orbital 1 increases in EDMFT from $0.544$ to $0.794$, while orbitals 2-3 are depleted from $0.811$ to $0.603$ and approach half-filling, a regime where correlation effects are expected to play a crucial role. This is confirmed by Eq.~\eqref{eq:z}: orbitals 2-3 have the smallest quasi-particle weight, $Z=0.442$. With the averaged interaction, instead, the occupation of orbital 1 remains close to its DFT value. 

The complete filling of pseudo-Cr\#2 in EDMFT is tied to the other prominent result of these calculations, the strong reduction of the effective interaction on the orbitals of pseudo-Cr\#2 reported in Tab.~\ref{tab:curlyU_combined}. To understand its origin let $A=\{1,2,3\}$ and $B=\{4,5\}$ denote the orbitals of pseudo-Cr\#1 and pseudo-Cr\#2, respectively. For any density-density tensor $X_{iijj}$, where $X \in \{ U, W, \mathcal{U}, \Pi^{\text{imp}} \} $, we call $X_{AB}$ the $3\times2$ matrix of the elements with $i\in A$ and $j\in B$, and analogously for $X_{AA}$, $X_{BB}$ and $X_{BA}$; products of blocks are matrix products over the orbital index. 

\begin{figure}[t]
\centering
\includegraphics[width=1\columnwidth]{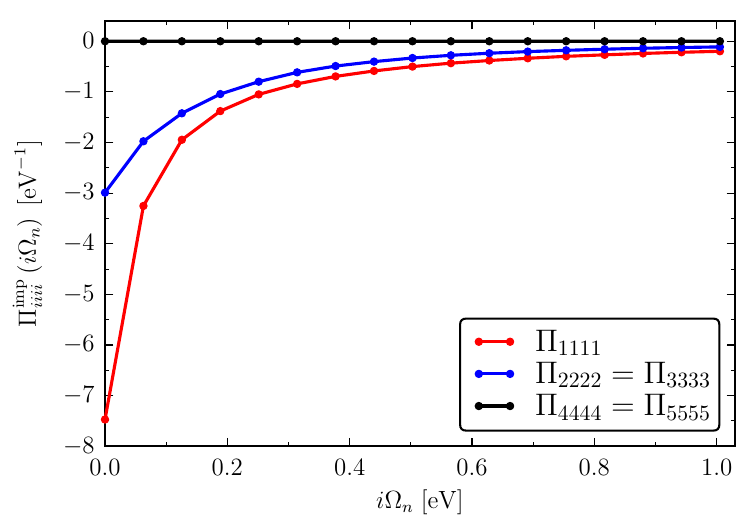}
\caption{Diagonal elements of the impurity polarization $\Pi^{\text{imp}}_{iiii}(i\Omega_n)$ obtained in EDMFT with the non-averaged interaction, as a function of bosonic Matsubara frequency. The red line refers to orbital 1 and the blue line to orbitals 2-3 of pseudo-Cr\#1. The black line refers to orbitals 4-5 of pseudo-Cr\#2, whose polarization is negligible ($|\Pi^{\text{imp}}_{4444}|<4\times10^{-5}$~eV$^{-1}$).}
\label{fig:PiEDMFT}
\end{figure}

\begin{figure}
\centering
\includegraphics[width=1\columnwidth]{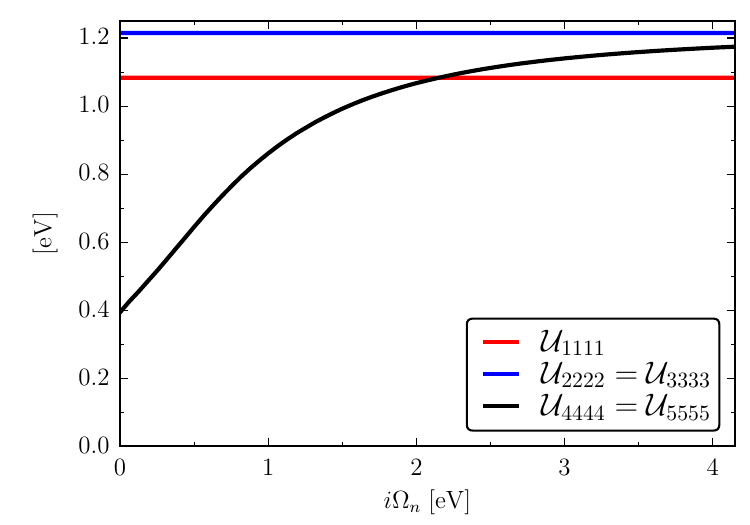}
\caption{Diagonal elements of the effective impurity interaction $\mathcal{U}_{iiii}(i\Omega_n)$ obtained in EDMFT with the non-averaged interaction, as a function of bosonic Matsubara frequency, with the color code of Fig.~\ref{fig:PiEDMFT}. The interaction on the orbitals of pseudo-Cr\#1 (red and blue lines) stays at its bare value, whereas that on the orbitals of pseudo-Cr\#2 (black line) is screened at low frequencies, in agreement with Eq.~\eqref{eq:curlyU_BB}.}
\label{fig:curlyU}
\end{figure}

Each pseudo-Cr\#2 trimer is coupled by $U_{AB}$ to two pseudo-Cr\#1 trimers, one in the same unit cell and one in the adjacent cell, so that $U_{AB}({\bf k})=U_{AB}\,(1+e^{-i{\bf k}\cdot{\bf c}})$ and $U_{BA}({\bf k})=U_{BA}\,(1+e^{i{\bf k}\cdot{\bf c}})$, while $U_{AA}$ and $U_{BB}$ do not depend on ${\bf k}$. If the orbitals of pseudo-Cr\#2 are completely filled, their charge cannot fluctuate and $\Pi_{BB}=\Pi_{AB}=0$. This is the case in the converged EDMFT solution: as shown in Fig.~\ref{fig:PiEDMFT}, the polarization on the orbitals of pseudo-Cr\#2 is about five orders of magnitude smaller than that on the orbitals of pseudo-Cr\#1. With this constraint on the charge response, Eq.~\eqref{eq:Wlat}, written as $W({\bf k})=U({\bf k})+U({\bf k})\,\Pi\,W({\bf k})$, can be solved block by block:
\begin{equation}
\begin{aligned}
\label{eq:W_blocks}
W_{AA}&=\left[1-U_{AA}\Pi_{AA}\right]^{-1}U_{AA},\\
W_{AB}({\bf k})&=\left[1-U_{AA}\Pi_{AA}\right]^{-1}U_{AB}({\bf k}),\\
W_{BB}({\bf k})&=U_{BB}+U_{BA}({\bf k})\,\Pi_{AA}\,W_{AB}({\bf k})\\
&=U_{BB}+\left|1+e^{-i{\bf k}\cdot{\bf c}}\right|^{2}\,U_{BA}\,\chi_{A}\,U_{AB},
\end{aligned}
\end{equation}
where
\begin{equation}
\label{eq:chiA}
\chi_{A}=\Pi_{AA}\left[1-U_{AA}\,\Pi_{AA}\right]^{-1}
\end{equation}
is the local negative charge response of a pseudo-Cr\#1 trimer and $W_{AA}$ does not depend on ${\bf k}$. In the local projection $W=1/N_{\bf k}\sum_{\bf k}W({\bf k})$ the factor $|1+e^{-i{\bf k}\cdot{\bf c}}|^{2}$ in Eq.~\eqref{eq:W_blocks}
averages to 2, 
so that the local projection of $W_{BB}({\bf k})$ becomes
\begin{equation}
W_{BB}=U_{BB}+2\,U_{BA}\,\chi_{A}\,U_{AB},
\end{equation}
while $U_{AB}({\bf k})$ averages to $U_{AB}$ and $W_{AB}=\left[1-U_{AA}\Pi_{AA}\right]^{-1}U_{AB}$. The self-consistency condition of Eq.~\eqref{eq:curlyU}, written as $W=\mathcal{U}+\mathcal{U}\,\Pi\,W$, has the same block structure as Eq.~\eqref{eq:W_blocks}, with the ${\bf k}$-independent $\mathcal{U}$ in place of $U({\bf k})$. Comparing it with the local $W_{AA}$, $W_{AB}$ and $W_{BB}$ one finds
\begin{equation}
\begin{aligned}
\label{eq:curlyU_BB}
\mathcal{U}_{BB}&=W_{BB}-U_{BA}\,\chi_{A}\,U_{AB} \\
&=U_{BB}+U_{BA}\,\chi_{A}\,U_{AB},\\
\mathcal{U}_{AA}&=U_{AA},\qquad \mathcal{U}_{AB}=U_{AB}.
\end{aligned}
\end{equation}
The converged solution fulfills Eq.~\eqref{eq:curlyU_BB} accurately, as shown in Fig.~\ref{fig:curlyU}. At $\Omega_n=0$ all the elements $\mathcal{U}_{iijj}$ with $i,j\in\{4,5\}$, which form the block $\mathcal{U}_{BB}$, are reduced by the same amount, $0.825$ eV (compare Tab.~\ref{tab:U_combined}(b) and Tab.~\ref{tab:curlyU_combined}), while the reduction of the same elements of the local screened interaction, $W_{BB}$, is twice as large, and this factor of two holds at all Matsubara frequencies. Both the pseudo-Cr\#1 block $\mathcal{U}_{AA}$ and the inter-trimer block $\mathcal{U}_{AB}$, i.e. the elements $\mathcal{U}_{iijj}$ with $i\le3$ and $j\ge4$, keep their bare values at all frequencies, while $\mathcal{U}_{BB}$ recovers its bare value above a few eV.

The reduced $\mathcal{U}_{BB}$ is what pushes the pseudo-Cr\#2 bands below the Fermi level. The infinite frequency limit of the impurity self-energy is the Hartree potential evaluated with the zero-frequency interaction $\mathcal{U}(i\Omega_n=0)$, 
so that the reduction of $\mathcal{U}_{BB}$ by $0.825$ eV lowers the potential felt by each of the $\approx4$ electrons of pseudo-Cr\#2 by $0.825\times4\approx3.3$ eV. Accordingly, the high-frequency limit of $\mathrm{Re}\,\Sigma_{4,5}$ is $3.80$ eV in EDMFT against $7.22$ eV in DMFT, and the effective splitting between orbitals 2-3 and orbitals 4-5 at $\omega_0$, which is $0.05$ eV both in DFT and in DMFT, becomes $3.5$ eV in EDMFT. This is the origin of the downward shift of the pseudo-Cr\#2 bands and of their complete filling. The same reduction ($0.821$ eV) and the same shift ($3.6$ eV) are found in EDMFT with the averaged interaction, which shows that they are produced by the nonlocal interaction along the chain and not by the orbital dependence of the interaction tensor.

\bibliography{ref}

\end{document}